\documentclass[lettersize,journal]{IEEEtran}
\usepackage{amsmath,amsfonts}
\usepackage{algorithmic}
\usepackage{algorithm}
\usepackage{array}
\usepackage{amsmath}
\usepackage{amssymb}
\usepackage{textcomp}
\usepackage{stfloats}
\usepackage{url}
\usepackage{verbatim}
\usepackage{graphicx}
\usepackage{cite}
\usepackage{color}
\usepackage{graphicx}  % To use resizebox
\usepackage{xcolor}    % To color text
\usepackage{colortbl}  % For table coloring
\usepackage{multirow}  % For multirow cells
\usepackage{tabularx}  % To automatically adjust column width
\usepackage{booktabs}
\usepackage{balance}
\usepackage{hyperref}
\usepackage{subcaption}
\usepackage{ragged2e}
\newcolumntype{L}[1]{>{\RaggedRight\arraybackslash}p{#1}}

\usepackage{lipsum} % 测试用

\newcolumntype{Y}{>{\raggedright\arraybackslash}X}

\usepackage{xcolor}
\usepackage{hyperref}

\hypersetup{
  colorlinks=true,  % 超链接显示为彩色（便于识别）
  citecolor=green,
  linkcolor=magenta,   % 内部链接颜色设为蓝色
  anchorcolor=black % 锚点颜色设为黑色
}
\definecolor{revisiondark}{RGB}{120,35,85}
\definecolor{partialobs}{RGB}{0,105,130}
\definecolor{systemfig}{RGB}{150,80,0}

\begin{document}

\title{Trustworthy Task Offloading Under Partial Observability via Task-Conditioned Service-Suitability Feedback}

\author{Peng Zhang, Minghui Min,~\IEEEmembership{Senior Member,~IEEE}, Shiyin Li, Xianbin Wang,~\IEEEmembership{Fellow,~IEEE}
        % <-this % stops a space
\thanks{ \emph{Corresponding author: Minghui Min}. Email: minmh@cumt.edu.cn.}
\thanks{Peng Zhang, Minghui Min, and Shiyin Li are with the School of Information and Control Engineering, China University of Mining and Technology, Xuzhou 221116, China. E-mails: minmh@cumt.edu.cn, zhang\_peng@cumt.edu.cn; lishiyin@cumt.edu.cn.}% <-this % stops a space
% \thanks{Hongliang Zhang is with the School of Electronics, Peking University, Beijing 100871, China. E-mails: hongliang.zhang92@gmail.com.}% <-this % stops a space
\thanks{Xianbin Wang is with the Department of Electrical and Computer Engineering, Western University, London, ON N6A 5B9, Canada. E-mails: xianbin.wang@uwo.ca.}% <-this % stops a space
% \thanks{Zhu Han is with the Department of Electrical and Computer Engineering at the University of Houston, Houston, TX 77004 USA, and also with the Department of Computer Science and Engineering, Kyung Hee University, Seoul, South Korea, 446-70. E-mail: hanzhu22@gmail.com.}% <-this % stops a space
%\thanks{Manuscript received April 19, 2021; revised August 16, 2021.}
}

\maketitle
\begin{abstract}
In reliability-sensitive yet dynamic mobile edge computing (MEC), terminals must make trustworthy offloading decisions without complete observation of edge-server service conditions and actions of other terminals. Existing trust-aware methods often rely on directly available or task-agnostic trust scores and rarely distinguish a delayed service assessment from the evidential support behind it. We propose task-conditioned service-suitability feedback (TCSF), a pre-decision cloud-to-terminal interface that converts the current task profile and frozen eligible service evidence into server-specific suitability scores and support confidence values. TCSF maintains consistent task-conditioned semantics between pre-decision guidance and post-execution evaluation, while confidence reflects task mapping, evidence sufficiency, and freshness. We formulate multi-terminal offloading under shared MEC contention as a decentralized partially observable Markov decision process and develop confidence-aware TCSF-prior-guided multi-agent proximal policy optimization (CTP-MAPPO). Its recurrent autoregressive actor performs gate--server--ratio control using TCSF observations and a bounded adjustment of the executable server distribution, while a confidence-qualified auxiliary prior regularizes server selection during training. Multi-seed experiments show that task conditioning increases mean cross-server Spearman correlation by 108.0\% over global scoring and counterfactual credit reduces final aggregate cost by 63.7\% versus the no-counterfactual ablation. External trust-aware comparisons reveal distinct service–cost operating points rather than universal superiority.
\end{abstract}


\section{Introduction}
\IEEEPARstart{W}{ith} the support of ubiquitous wireless infrastructure, mobile edge computing (MEC) can empower resource-constrained terminals by offloading diverse tasks to nearby edge servers within cloud--edge--terminal architectures \cite{Yan2026Collaborative, DONGJEIT2024}. For reliability-sensitive applications, however, efficient communication and computing alone do not guarantee trustworthy execution for a particular task. An edge server may fail to complete a task correctly, making execution fidelity a primary concern \cite{Liu2025TSC}. Its service may also become unavailable or interrupted because of resource faults, which affects execution continuity \cite{Chen2026Continuity}. In addition, a server may misreport its capabilities or execution-related behavior, making the credibility of its service information another concern \cite{Wang2025Honesty}. These heterogeneous service risks imply that trustworthy offloading must consider not only whether a task can be executed efficiently, but also whether a candidate server is suitable for the current task and how much workload should be exposed to it.

Furthermore, the importance of these service properties is task dependent. Different tasks place different emphasis on service continuity, execution fidelity, and behavioral honesty, making server suitability inherently context-dependent \cite{Chen2026Continuity}. Task-specific trust-semantics assessment has shown that collaborator evaluation can be conditioned on the task to be executed \cite{Zhu2026Trust}. A reliability-oriented task offloading study shows that the objective priorities can vary with task and operating conditions \cite{nasir2026relto}. These observations suggest that a global server reputation cannot adequately represent whether a candidate server is suitable for a particular task. This motivates task-conditioned service suitability.

Constructing such task-conditioned service guidance is further complicated by the information asymmetry between the cloud and terminals. The trusted cloud can maintain historical service records and verified post-execution evidence, whereas a terminal observes only its local task information, delayed communication rate, and compact cloud-provided guidance \cite{Gu2024CET}. Current service conditions and the same-slot offloading decisions of other terminals remain hidden \cite{Aggarwal2026Distributed}. Trustworthy offloading is therefore not a full-information server-ranking problem, but a sequential decision problem under partial observability. The key question is how delayed cloud-retained service evidence can be transformed into task-relevant and reliability-qualified pre-decision guidance, and how to use this guidance for joint server selection and task offloading under hidden multi-terminal contention.

Existing studies provide several foundations for this problem. Trust-aware offloading methods commonly represent trust as a directly available service-level quantity and incorporate it through filtering, constraints, or reward design \cite{xu2025trustworthy_twc, xu2025secure_iotj}. Learning-based offloading methods can accommodate local or delayed network and execution observations \cite{li2025mappo_mec, tang2022drlTaskOffloadingTMC}, but they generally do not quantify how strongly a delayed, task-conditioned service assessment is supported. More recently, task-specific trust-semantics distillation has shown that a server-side agent can use centralized historical information to provide task-dependent guidance for lightweight collaborator selection \cite{Zhu2026Trust}. It does not, however, address joint server selection and task offloading under shared MEC contention.

Based on the above discussion, trustworthy task offloading under partial observability faces three coupled challenges. First, the cloud must use only evidence that is eligible before the current decision to construct task-conditioned service guidance. Second, support for this guidance varies between task-server pairs because task matching, evidence sufficiency, and evidence freshness are all server dependent. Third, terminals act without observing the same-slot choices of others, so several terminals may favor the same service-suitable server and create hidden contention \cite{gao2024largeScaleMARLMEC}. This coupling is important because server selection determines the service context, whereas the offloading ratio determines workload exposure and each terminal's contribution to shared MEC contention.

To address the first two challenges, we propose task-conditioned service-suitability feedback (TCSF), a pre-decision cloud-to-terminal feedback interface. For each task, the cloud maps its profile into a service preference over continuity, execution fidelity, and behavioral honesty \cite{Chen2026Continuity, Wang2025Honesty}. 
For each candidate server, TCSF provides a task-conditioned suitability estimate and a separate measure of its evidential support. The same task-conditioned preference is used for pre-decision guidance and post-execution service evaluation, ensuring consistent service-suitability semantics.

To address the third challenge, we formulate a cooperative decentralized partially observable Markov decision process (Dec-POMDP) and develop confidence-aware TCSF-prior-guided multi-agent proximal policy optimization (CTP-MAPPO) on a recurrent MAPPO backbone \cite{yu2022mappo, ni2022recurrent_pomdp}.
Its gate--server--ratio actor uses TCSF observations, bounded executable server-distribution adjustment, and a training-only confidence-qualified auxiliary prior \cite{Wang2024HybridPPO}. The auxiliary prior regularizes server-selection learning, whereas the cooperative return remains the primary control signal. The centralized return critic provides cooperative generalized advantage estimation (GAE) \cite{schulman2016gae}, while a training-only action critic constructs reliability-qualified counterfactual credit over valid local actions. The blended advantage updates the joint
policy through PPO.

We conduct information experiments to examine task-conditioned server rankings and evidence-support confidence. We further evaluate guidance configurations, the counterfactual-credit ablation, external trust-aware comparisons, and runtime overhead. The main contributions are summarized as follows.
\begin{enumerate}
\item
We formulate trustworthy multi-terminal partial offloading under partial observability and shared finite MEC computing capacity. Each terminal acts from its local task state, delayed communication, and compact cloud-provided service guidance, without observing current server conditions, same-slot actions of other terminals, or raw cloud-side service records. This formulation captures both service uncertainty and hidden contention in joint server-and-workload control.

\item
We introduce TCSF, which maps the current task profile and frozen eligible service evidence into server-specific suitability scores and support confidence values. Unlike global node reputation, the score represents the suitability of a candidate server for the current task, while confidence explicitly reflects task-mapping quality, evidence sufficiency, and evidence freshness. The same task-conditioned preference guides pre-decision feedback and post-execution service evaluation, preserving consistent service-suitability semantics.

\item
We develop CTP-MAPPO to incorporate TCSF into decentralized gate–server–ratio control under hidden MEC contention. A confidence-qualified auxiliary prior and bounded executable server-distribution adjustment guide server selection, while a training-only action critic provides prediction-quality-gated counterfactual credit. The blended advantage updates the complete structured policy through a single PPO likelihood ratio.

\item
We conduct multi-seed evaluations of TCSF ranking information and support confidence, guidance configurations, counterfactual-credit ablation, external trust-aware comparisons, and runtime overhead. The results demonstrate more informative task-conditioned rankings, improved finite-budget aggregate-cost learning from counterfactual credit, and distinct service--cost operating points across the compared policies.

\end{enumerate}

The remainder of this paper is organized as follows. Section \ref{RelatedWork} reviews related work. Sections \ref{sec:system_model} and \ref{sec:tcsf_generation} present the system model and TCSF, respectively. Section \ref{sec:drl_offloading} introduces CTP-MAPPO, followed by simulation results in Section \ref{sec:simulation}. Section \ref{sec:conclusion} concludes the paper.

\section{Related Work}
\label{RelatedWork}
%This section reviews the four research lines most closely related to TCSF-guided trustworthy offloading. Table~\ref{tab:related_work} summarizes the main comparison.

\begin{table*}[t]
\caption{Comparison of Representative Studies in Service Semantics, Evidence Treatment, and Decision Integration.}
\label{tab:related_work}
\centering
\footnotesize
\renewcommand{\arraystretch}{1.0}
\setlength{\tabcolsep}{3.2pt}

\begin{tabular}{@{}
L{0.16\textwidth}
L{0.15\textwidth}
L{0.20\textwidth}
L{0.21\textwidth}
L{0.21\textwidth}
@{}}
\toprule
\textbf{Research line}
&
\textbf{Task / service focus}
&
\textbf{Information basis}
&
\textbf{Evidence treatment}
&
\textbf{Decision integration}
\\
\midrule

Task-specific and context-aware trust assessment
\cite{Zhu2026Trust,cheng2025mfte}
&
Task-dependent collaborator trust and multifactor node trust
&
Centralized historical memory; node behavior, reliability,
and reputation records
&
Task-specific trust inference; recommendation filtering based on similarity, timeliness, and fuzzy logic
&
Task-dependent collaborator selection or node-trust evaluation
\\
\addlinespace[1.5pt]

Trustworthy and reliability-aware MEC
\cite{bounaira2025trustworthy,huang2026tovec}
&
Task/node credibility and trustworthy MEC cooperation
&
Task sensitivity, historical completion, collaboration feedback,
and digital-twin trust information
&
Dynamic trust updating and historical reputation aggregation
&
Trust-guided offloading optimization or game-based coordination
\\
\addlinespace[1.5pt]

Task-aware and semantic-aware offloading
\cite{ji2024semantic_twc,wu2025aigcoffloading}
&
Semantic task utility, application-specific QoE,
and performance requirements
&
Task semantics, application requirements,
and communication--computation states
&
Task-dependent utility and QoE evaluation;
historical service-evidence support not explicit
&
Joint task offloading and resource allocation
\\
\addlinespace[1.5pt]

Partial-observation / structured-action MEC
\cite{li2025mappo_mec,wang2025hybridmec}
&
Cooperative offloading and hybrid resource-control actions
&
Agent-local task, network, and resource observations
&
Partial observability addressed through learned policies 
&
Decentralized MAPPO-based or hybrid-action offloading control
\\

\midrule

\textbf{Proposed TCSF-guided offloading}
&
\textbf{Task-conditioned service suitability}
across continuity, fidelity, and honesty
&
Current task profile and frozen eligible cloud service evidence
&
\textbf{Separate suitability--support feedback};
confidence from task mapping, evidence sufficiency, and freshness
&
\textbf{Confidence-qualified auxiliary prior and bounded
server adjustment} for recurrent gate--server--ratio control
\\

\bottomrule
\end{tabular}
\end{table*}

\subsection{Task-Specific and Context-Aware Trust Assessment}
Recent edge-trust studies have moved beyond static reputation by incorporating task context, behavioral evidence, and multifactor trust information. Task-specific trust-semantics distillation uses centralized historical memory to provide task-dependent collaborator guidance \cite{Zhu2026Trust}, while trusted resource matching incorporates task-specific trust relationships into resource selection \cite{Zhu2026TNSE}. Trust-based offloading addresses dishonest reports of edge-server computing resources \cite{Wang2025Honesty}, and multi-factor trust evaluation combines behavioral and reputation evidence with recommendation filtering based on similarity, timeliness, and fuzzy logic \cite{cheng2025mfte}. These studies highlight the value of task-aware assessment and evidence-sensitive trust evaluation, motivating closer attention to the evidential support underlying task-specific service assessments.

\subsection{Trustworthy and Reliability-Aware MEC Offloading}
Trustworthy and reliability-aware MEC offloading incorporates trust, execution reliability, and resource risks into decision making. TOVEC evaluates task and node trust using task sensitivity, historical completion quality, and collaboration feedback \cite{huang2026tovec}, while digital-twin-assisted trust management combines trust estimates with hierarchical game-based offloading \cite{bounaira2025trustworthy}. Reliability-aware multi-agent offloading further leverages digital twins to estimate task completion times and edge-node failure rates \cite{Chen2026Continuity}, and trust-aware caching-constrained offloading incorporates trust into caching and task allocation \cite{zhu2026tcto}. In these methods, trust or reliability influences filtering or optimization decisions. TCSF instead specifies how frozen eligible service records yield task-conditioned suitability and explicit support confidence before decentralized server-and-workload decisions.

\subsection{Task-Aware and Semantic-Aware Offloading}
Task-aware offloading adapts wireless and computing resources to application requirements. Semantic-aware methods jointly optimize semantic extraction, communication, and edge computation according to task utility or QoE \cite{ji2024semantic_twc, chen2024semantic_multitask}. Delay-sensitive offloading incorporates latency requirements and delay-violation behavior into caching and resource decisions \cite{dong2025delaysensitive}, whereas MEC-empowered AIGC offloading uses application-specific QoE criteria for inference placement and resource allocation \cite{wu2025aigcoffloading}. These studies demonstrate the importance of task requirements in adapting execution and resource allocation. In our work, however, task context plays a complementary role by determining the relative importance of service continuity, execution fidelity, and behavioral honesty when interpreting historical server behavior.

\subsection{Learning-Based MEC Offloading under Partial Observation and Structured Actions}
Learning-based MEC offloading addresses dynamic tasks, wireless conditions, and shared edge resources through decentralized or multi-agent control. MAPPO enables cooperative offloading from agent-local information \cite{li2025mappo_mec}, while parameterized and hybrid policies decouple heterogeneous offloading variables \cite{Wang2024HybridPPO,wang2025hybridmec}. RELTO further combines hybrid-action PPO with context-aware weighting of reliability, latency, and energy objective \cite{nasir2026relto}. These methods effectively handle partial observability and structured actions, but they do not explicitly distinguish task-conditioned server suitability from the amount and freshness of evidence supporting that assessment.
The key distinction is that TCSF provides task-conditioned suitability and its evidential support as separate pre-decision signals, while CTP-MAPPO integrates them into structured offloading decisions under unobserved multi-terminal contention.

\section{System Model and Problem Formulation}
\label{sec:system_model}
This section defines the information boundary, partial-offloading model, post-execution service evidence, and cooperative trustworthy offloading objective.

\subsection{System and Information Model}

\begin{figure}[!t]
    \centering
    \includegraphics[height=2.4 in]{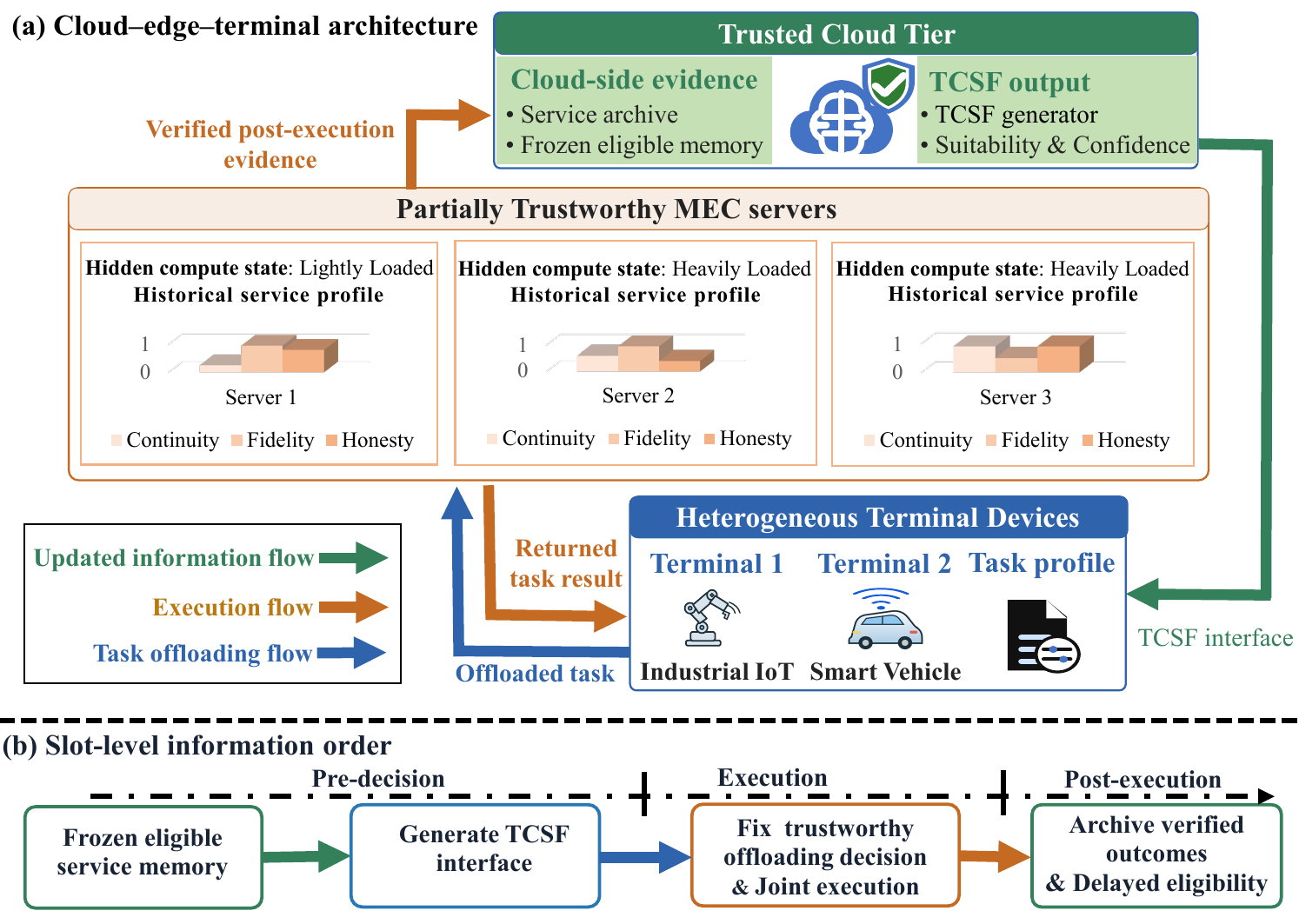}
    \caption{System model and information timing for TCSF-guided trustworthy partial offloading. (a) Cloud–edge–terminal architecture. (b) Slot-level information order.}
    \label{fig:tcsf_information_order}
\end{figure}

We consider a time-slotted cloud--edge--terminal MEC system with terminals $\mathcal N=\{1,2,\ldots,N\}$, MEC servers $\mathcal M=\{1,2,\ldots,M\}$, and a trusted cloud-based evaluator, where $t\in\mathcal T=\{1,2,\ldots,T\}$ indexes decision slots. As shown in Fig.~\ref{fig:tcsf_information_order}, the cloud is assumed uncompromised and retains verified post-execution service records, whereas MEC-side service may be degraded by fake or unreliable execution, failure-induced service disruption, or dishonest reporting \cite{Liu2025TSC}, \cite{Chen2026Continuity}, \cite{Wang2025Honesty}. We assume that normalized service evidence can be obtained through trusted post-execution monitoring and result verification.
%Verification is beyond our scope, and cloud-side record retention defines an information-access boundary rather than a formal privacy guarantee.

Following representative MEC task models \cite{dong2025delaysensitive,wang2025hybridmec}, terminal $i$ generates a task characterized by
\begin{equation}
\mathcal D_i(t) = \{d_i(t),c_i(t),\tau_i^{\max}(t),e_i^{\max}(t),\rho_i(t)\},
\end{equation}
where $d_i(t)$ and $c_i(t)$ denote input size and CPU cycles per bit, $\tau_i^{\max}(t)$ and $e_i^{\max}(t)$ are the latency and energy budgets, and $\rho_i(t)\in[0,1]$ denotes sensitivity to unreliable service.
Its persistent device descriptor is
\begin{equation}
\boldsymbol{\chi}_i
=
\big[
f_i^{\mathrm{l}},
P_i,
u_i
\big]^{\mathsf T},
\end{equation}
where $f_i^{\mathrm{l}}$, $P_i$, and $u_i$ characterize local computing and transmission capability.

Fig.~\ref{fig:tcsf_information_order}(b) summarizes the information timing. Before any decision in slot $t$, the cloud freezes the eligible service memory $\mathcal H(t^-)$ and generates $\mathcal F_i^{\mathrm{TCSF}}(t)$ using only the current task, device descriptor and this frozen history. Each terminal then selects its local action without observing current server conditions or same-slot actions of other terminals. Post-execution evidence is collected only after the joint execution and can therefore affect TCSF responses only in future slots.  For clarity, we list the key notations in Table \ref{tab:core_notation}.

\subsection{Partial Offloading, MEC Contention, and Service Risk}

Let $g_i(t)\in\{0,1\}$ indicate whether terminal $i$ uses MEC execution. When $g_i(t)=1$, the terminal selects server $m_i(t)\in\mathcal M$ and a positive offloading ratio $p_i(t)\in\mathcal P^+\subset(0,1]$. We define the effective offloading fraction as
\begin{equation}
\nu_i(t)=g_i(t)p_i(t).
\end{equation}
When \(g_i(t)=0\), the task is processed locally with \(\nu_i(t)=0\). For notational convenience, \(p_i(t)=0\) on this branch, while the server index is inactive.

Following standard wireless transmission and partial-computation models widely adopted in recent MEC offloading studies \cite{dong2025delaysensitive,wu2025aigcoffloading}, the uplink rate $R_{i,m_i(t)}$ from terminal $i$ to server $m$ is modeled using the Shannon-rate abstraction as
\begin{equation}
R_{i,m_i(t)}(t)
=
B\log_2
\left(
1+
\frac{P_ih_{i,m_i(t) }(t)}{\sigma^2}
\right),
\end{equation}
where $B$ is the allocated bandwidth, $h_{i,m_i(t)}(t)$ is the channel gain, and $\sigma^2$ is the noise power.
Accordingly, the transmission delay $T_{i,m_i(t)}^{\mathrm{tr}}$ and transmission energy $E_{i,m_i(t)}^{\mathrm{tr}}$ are given by
\begin{align}
T_{i,m_i(t)}^{\mathrm{tr}}(t)
&=
\frac{\nu_i(t)d_i(t)}
{R_{i,m_i(t)}(t)},\\
E_{i,m_i(t)}^{\mathrm{tr}}(t)
&=
P_iT_{i,m_i(t)}^{\mathrm{tr}}(t).
\end{align}
Using the standard CPU-cycle model adopted in MEC partial-offloading studies \cite{wang2025hybridmec,dong2025delaysensitive}, the locally executed workload has delay $T_i^{\mathrm{l}}$ and energy $E_i^{\mathrm{l}}$ at slot $t$, which are
\begin{align}
T_i^{\mathrm{l}}(t)
&=
\frac{[1-\nu_i(t)]d_i(t)c_i(t)}
{f_i^{\mathrm{l}}},\\
E_i^{\mathrm{l}}(t)
&=
u_i(f_i^{\mathrm{l}})^2
[1-\nu_i(t)]d_i(t)c_i(t).
\end{align}

Recent multi-user MEC studies emphasize that finite edge-computing capacity is shared among simultaneously offloaded tasks and that server selection therefore induces inter-user resource contention \cite{wang2025hybridmec,huang2026crossarea}. To isolate this coupling from radio-side interference, we assume orthogonal uplinks and instantiate the shared computing resource using a fixed work-conserving
proportional-sharing scheduler. Let $w_{i,{m_i(t)}}(t) = \nu_i(t)d_i(t)c_i(t)$ denote the number of CPU cycles offloaded by terminal $i$ to server $m$. The aggregate workload $W_m(t)$ assigned to server $m$ is given by
\begin{equation}
W_m(t)
=
\sum_{j\in\mathcal N}
\mathbb{I}\!\left\{g_j(t)=1,\;m_j(t)=m\right\}
w_{j,m}^{\rm o}(t).
\label{AggWorkload}
\end{equation}
For $W_{m}(t)>0$, the instantaneous computing rate allocated to terminal $i$
at server $m$ is
\begin{equation}
f_{i,m}^{\mathrm{e}}(t)
=
F_m\alpha_m(t)
\frac{w_{i,{m_i(t)}}(t)}{W_m(t)},
\end{equation}
where $F_m$ denotes the nominal computing capacity of server $m$, while $\alpha_m(t)$ is its hidden effective-capacity factor, reflecting the computing resources available during slot $t$.
Hence,
\begin{equation}
T_{i,m}^{\mathrm{e}}(t)
=
\frac{w_{i,m_i(t)}(t)}
     {f_{i,m_i(t)}^{\mathrm{e}}(t)}
=
\frac{W_{m}(t)}{F_m\alpha_m(t)}.
\end{equation}
Assuming parallel local and edge execution for divisible tasks and negligible result-merging delay \cite{dong2025delaysensitive,hou2024hierarchicalTaskOffloadingTWC}, the completion delay is the maximum of the local and offloaded execution times. For \(g_i(t)=1\), the offloaded branch includes transmission and shared edge-computation delays, and terminal energy comprises local computation and transmission energy. For \(g_i(t)=0\), only local execution is active, yielding \(T_i(t)=T_i^{\mathrm{l}}(t)\) and \(E_i(t)=E_i^{\mathrm{l}}(t)\).
Otherwise, the task completion delay $T_i(t)$ and terminal-side energy
consumption $E_i(t)$ are $T_i(t) = \max\left\{ T_i^{\mathrm{l}}(t), g_i(t) (T_{i,m_i(t)}^{\mathrm{tr}}(t) + T_{i,m_i(t)}^{\mathrm{e}}(t)) \right\} $ and $E_i(t) = E_i^{\mathrm{l}}(t) + g_i(t)E_{i,m_i(t)}^{\mathrm{tr}}(t)$.

Motivated by fake or unreliable service execution \cite{Liu2025TSC}, failure-induced service disruption \cite{Chen2026Continuity}, and dishonest server reporting \cite{Wang2025Honesty}, we represent post-execution service evidence using three normalized dimensions.

\noindent\textbf{Definition 1 (Post-Execution Service Evidence):}
For an offloaded task, we denote the selected-server post-execution service-evidence vector $\mathbf z_{i,m_i(t)}(t)$ by
\begin{equation}
\label{eq:post_evidence}
\mathbf z_{i,m_i(t)}(t)
=
\left[
z_{i,m_i(t)}^{\mathrm{con}}(t),
z_{i,m_i(t)}^{\mathrm{fid}}(t),
z_{i,m_i(t)}^{\mathrm{hon}}(t)
\right]^{\mathsf T}
\in[0,1]^3 .
\end{equation}
The three dimensions characterize distinct aspects of verified server behavior. Continuity reflects service availability during the execution interval, fidelity measures the fraction of computation verified as correct, and honesty evaluates agreement between server-reported and verified execution outcomes. Their verification and normalization are assumed to be provided by the trusted monitoring mechanism rather than optimized by the offloading controller.

Recent reliability-oriented MEC offloading jointly considers reliability with conventional performance objectives such as latency and energy \cite{nasir2026relto}. To additionally account for the workload exposed to the selected server, we define the realized service-risk exposure as follows.

\noindent\textbf{Definition 2 (Realized Task-Conditioned Service Risk):}
For task-conditioned preference $\boldsymbol{\mu}_i(t)\in\Delta^3$, the realized suitability of the selected server and the associated risk exposure are
\begin{align}
S_{i,m_i(t)}(t)
&=
\boldsymbol{\mu}_i^{\mathsf T}(t)
\mathbf z_{i,m_i(t)}(t), \label{eq:suitability}
\\
\Phi_i(t)
&=
\nu_i(t)\rho_i(t)
\left[
1-S_{i,m_i(t)}(t)
\right],
\end{align}
where $\Phi_i(t)=0$ for local execution.

\subsection{Cooperative Trustworthy Offloading Objective}

Following multi-objective MEC formulations, we normalize latency and energy by their task-specific budgets and penalize realized service-risk exposure and budget violations \cite{wu2025aigcoffloading,nasir2026relto}.
The normalized latency $\bar T_i(t)$ and energy consumption $\bar E_i(t)$ are defined as
\begin{equation}
\bar T_i(t)
=
\frac{T_i(t)}{\tau_i^{\max}(t)},
\qquad
\bar E_i(t)
=
\frac{E_i(t)}{e_i^{\max}(t)}.
\end{equation}

The per-slot trustworthy offloading cost $C_i(t)$ is
\begin{equation}
\begin{aligned}
\label{eq:trustworthy_cost}
C_i(t)
={}&
\beta_{\tau}\bar T_i(t)
+
\beta_e\bar E_i(t)
+
\beta_{\Phi}\Phi_i(t)                                      \\
&+
\omega_{\tau}
[\bar T_i(t)-1]^+
+
\omega_e
[\bar E_i(t)-1]^+,
\end{aligned}
\end{equation}
where $\beta_\tau\ge0$ and $\beta_e\ge0$ control the ordinary latency--energy tradeoff, and $\beta_\Phi\ge0$ specifies the controller's aversion to realized service-risk exposure. $\omega_\tau\ge0$ and $\omega_e\ge0$ determine the additional penalty applied only when the corresponding service budget is exceeded. $[x]^+\triangleq\max\{x,0\}$ denotes the positive-part operator.

Let $\mathfrak P$ denote the set of decentralized policies $\boldsymbol{\Pi}$ based only on terminal-local histories and valid gate–server–ratio actions. The cooperative trustworthy offloading problem is
\begin{align}
\label{problem}
\mathrm{P1}:\quad
\min_{\boldsymbol{\Pi}\in\mathfrak P}
&\;
\mathbb E_{\boldsymbol{\Pi}}
\left[
\sum_{t=1}^{T}
\frac{1}{N}
\sum_{i\in\mathcal N}C_i(t)
\right]
\end{align}
$\mathrm{P1}$ contains two coupled forms of uncertainty: service uncertainty due to hidden current service conditions and selected-server-only evidence and coordination uncertainty due to unobserved same-slot actions. Section~\ref{sec:tcsf_generation} addresses the former through the TCSF interface, whereas Section \ref{sec:drl_offloading} addresses the joint effect through decentralized cooperative control.

\begin{table}[t]
\caption{Core Notation.}
\label{tab:core_notation}
\centering
\footnotesize
\renewcommand{\arraystretch}{1.08}
\setlength{\tabcolsep}{2.5pt}
\begin{tabular}{
@{}p{0.375\columnwidth}
p{0.60\columnwidth}@{}}
\hline
\textbf{Notation}
&
\textbf{Definition}
\\
\hline

$\mathcal N,\mathcal M,\mathcal P^+$
&
Sets of terminals, candidate MEC servers, and positive
offloading ratios
\\

$D_i(t),\boldsymbol{\chi}_i$
&
Current task profile and persistent device descriptor of
terminal $i$
\\

$t,\mathcal T$
& Slot index and set of decision slots
\\

$g_i(t),m_i(t),p_i(t),\nu_i(t)$
&
Offloading gate, selected server, positive offloading ratio,
and effective offloaded fraction
\\

$\alpha_m(t),
 w_{i,{m_i(t)}}(t),W_m(t)$
&
Hidden effective server-capacity factor, offloaded CPU cycles,
and aggregate server workload
\\

$\mathbf z_{i,m_i(t)}(t),
 \boldsymbol{\mu}_i(t)$
&
Selected-server post-execution evidence and task-conditioned
service preference
\\

$\mathcal B(t),
 \mathcal H(t^-)$
&
Complete service archive and frozen eligible memory
\\

$\mathcal F_i^{\mathrm{TCSF}}(t)$
&
Task-conditioned service-suitability feedback interface
\\

$S_{i,m_i(t)}(t), \Phi_i(t), C_i(t)$
& Realized suitability of the selected server,
service-risk exposure, and per-slot cost 
\\

$\widehat S_{i,m}(t),\,\xi_{i,m}(t)$ 
&
Estimated suitability and evidence-support
confidence 
\\

$q_i(\cdot\mid t),
 R(t)$
&
Confidence-qualified server prior and cooperative MAPPO
reward
\\

$\phi,\omega,\psi$ &
Actor, return-critic, and
action-critic parameters \\

\hline
\end{tabular}

\end{table}

\section{Cloud-side Generation of Task-conditioned Service-suitability Feedback}
\label{sec:tcsf_generation}

\subsection{TCSF Interface and Task-Conditioned Preference}

Given the current task profile, device descriptor and frozen eligible service memory, TCSF outputs server-specific suitability scores and support confidence without exposing raw service records.

\noindent\textbf{Definition 3 (Task-Conditioned Service-Suitability Feedback):}
For task $D_i(t)$ and frozen eligible memory $\mathcal H(t^-)$, TCSF is defined as the following pre-decision mapping
\begin{equation}
\mathcal G_{\mathrm{TCSF}}:
\bigl(\mathcal D_i(t),\boldsymbol\chi_i,
\mathcal H(t^-)\bigr)
\mapsto
\mathcal F_i^{\mathrm{TCSF}}(t),
\end{equation}
\begin{equation}
\mathcal F_i^{\mathrm{TCSF}}(t)
=
\left\{
\hat{S}_{i,m}(t),
\xi_{i,m}(t)
\right\}_{m\in\mathcal M},
\end{equation}
where $\hat{S}_{i,m}(t)\in[0,1]$ denotes the estimated suitability of server $m$ for the current task based on eligible historical evidence. $\xi_{i,m}(t)\in[0,1]$ characterizes the support provided by task-mapping quality, evidence sufficiency, and evidence freshness. Operationally, $\mathcal G_{\mathrm{TCSF}}$ converts task requirements and eligible historical service evidence into compact pre-decision guidance.

The three service-evidence dimensions in Section \ref{sec:system_model} specify the complementary aspects of server behavior considered in our model. Task-specific trust-semantics assessment shows that collaborator evaluation can be conditioned on the task to be executed \cite{Zhu2026Trust}, while recent offloading studies adopt context-aware objective weighting and application-specific QoE criteria \cite{wu2025aigcoffloading,nasir2026relto}. These observations motivate allowing the relative importance of continuity, execution fidelity, and behavioral honesty to vary with the current task.

\noindent\textbf{Definition 4 (Task-Conditioned Service Preference):}
The task-conditioned service-preference vector $\boldsymbol\mu_i(t)$ is given by
\begin{equation}
\boldsymbol{\mu}_i(t)
=
[
\mu_{i,\mathrm{con}}(t),
\mu_{i,\mathrm{fid}}(t),
\mu_{i,\mathrm{hon}}(t)
]^{\mathsf T}
\in\Delta^3,
\label{preferences}
\end{equation}
where the three components $\mu_i^{\mathrm{con}}(t), \mu_i^{\mathrm{fid}}(t), \mu_i^{\mathrm{hon}}(t)$ specify the relative importance of service continuity, execution fidelity, and behavioral honesty for the current task. The same preference vector is used in both pre-decision TCSF construction and post-execution service-risk evaluation.

To obtain a reproducible and policy-independent task preference, the cloud uses a fixed codebook containing reference task profiles and service-preference vectors. The same feature-wise normalization \(\mathcal N_{\mathrm{f}}\) is applied to both current tasks and reference profiles. The normalized task descriptor $\mathbf{q}_i(t)$ is
\begin{equation}\label{eq:descriptor}
\mathbf{q}_i(t)
=
\mathcal N_{\mathrm{f}}
\left(
\left[
d_i(t),
c_i(t),
\tau_i^{\max}(t),
e_i^{\max}(t),
\rho_i(t)
\right]^{\mathrm T}
\right).
\end{equation}
We retrieve the $K$ most similar profiles and compute the retrieved preference $\bar{\boldsymbol\mu}_i(t)$ by
\begin{subequations}\label{eq:pref_retrieval}
\begin{align}
s_{i,\ell}(t)
&=
\frac{\mathbf q_i^{\mathsf T}(t)\mathbf q_\ell^{\rm p}}
{\|\mathbf q_i(t)\|_2\|\mathbf q_\ell^{\rm p}\|_2},
\label{eq:pref_similarity}\\
w_{i,\ell}(t)
&=
\frac{\exp(s_{i,\ell}(t)/\tau_{\rm ret})}
{\sum_{r\in\mathcal K_i^{\rm ret}(t)}
\exp(s_{i,r}(t)/\tau_{\rm ret})},
\label{eq:retrieval weights}\\
\bar{\boldsymbol\mu}_i(t)
&=
\sum_{\ell\in\mathcal K_i^{\rm ret}(t)}
w_{i,\ell}(t)\boldsymbol\mu_\ell^{0},
\label{eq:pref_weight}
\end{align}
\end{subequations}
where $s_{i,\ell}(t)$ is the cosine similarity, $w_{i,\ell}(t)$ is the normalized retrieval weight, and $\tau_{\rm ret}>0$ controls the concentration of the retrieval weights. $\mathbf q_\ell^{\rm p}$ is a reference task profile and $\boldsymbol\mu_\ell^{0}$ is its associated service-preference vector.

Task-specific latency and energy requirements are widely used to characterize the urgency and resource sensitivity of MEC tasks \cite{dong2025delaysensitive,wu2025aigcoffloading}.
We therefore construct a bounded task-tightness vector $\boldsymbol\kappa_i(t)$ based on the all-local latency and energy relative to their task budgets as
\begin{equation}\label{eq:task_tightness}
\boldsymbol\kappa_i(t)
=
\left[
\frac{\chi_{i,\tau}(t)}{1+\chi_{i,\tau}(t)},
\frac{\chi_{i,e}(t)}{1+\chi_{i,e}(t)},
\rho_i(t)
\right]^{\mathsf T},
\end{equation}
where
$\chi_{i,\tau}(t)=d_i(t)c_i(t)/
[f_i^{\rm l}\tau_i^{\max}(t)]$
and
$\chi_{i,e}(t)=
u_i(f_i^{\rm l})^2d_i(t)c_i(t)/e_i^{\max}(t)$. The final task-conditioned service preference $\boldsymbol\mu_i(t)$ is
\begin{equation}\label{eq:task_preference}
\boldsymbol\mu_i(t)
=
\Pi_{\Delta^3}
\!\left[
\bar{\boldsymbol\mu}_i(t)
+
\lambda_{\rm rule}\mathbf W
\boldsymbol\kappa_i(t)
\right],
\end{equation}
where \(\lambda_{\mathrm{rule}}\geq0\) controls the preference adjustment, \(\mathbf W\in\mathbb R^{3\times3}\) maps task tightness to preference corrections, and \(\Pi_{\Delta^3}\) projects the adjusted vector onto the probability simplex. Equations~(\ref{eq:descriptor})--(\ref{eq:task_preference}) determine the task-conditioned service preference used to interpret historical server evidence rather than directly select a server.

Motivated by context-aware multi-factor trust evaluation \cite{cheng2025mfte,yang2025dynamictrust}, we quantify the support for the task-to-preference mapping using $c_i^{\mathrm{map}}(t)\in[0,1]$, defined as the product of three factors. Specifically, retrieval relevance is the $w_{i,\ell}(t)$-weighted mean of normalized similarities $(1+s_{i,\ell}(t))/2$. Preference consistency is one minus half the retrieval-weighted average of the sum of absolute differences across the three service-preference dimensions between each reference preference $\boldsymbol{\mu}_\ell^0$ and the retrieved aggregate $\bar{\boldsymbol{\mu}}_i(t)$. Projection stability exponentially penalizes the sum of absolute changes across the three preference components introduced by simplex projection in (\ref{eq:task_preference}), with coefficient $\beta_{\mathrm{proj}}\geq0$.

\begin{figure*}[!t]
\centering
\includegraphics[height=3.2 in]{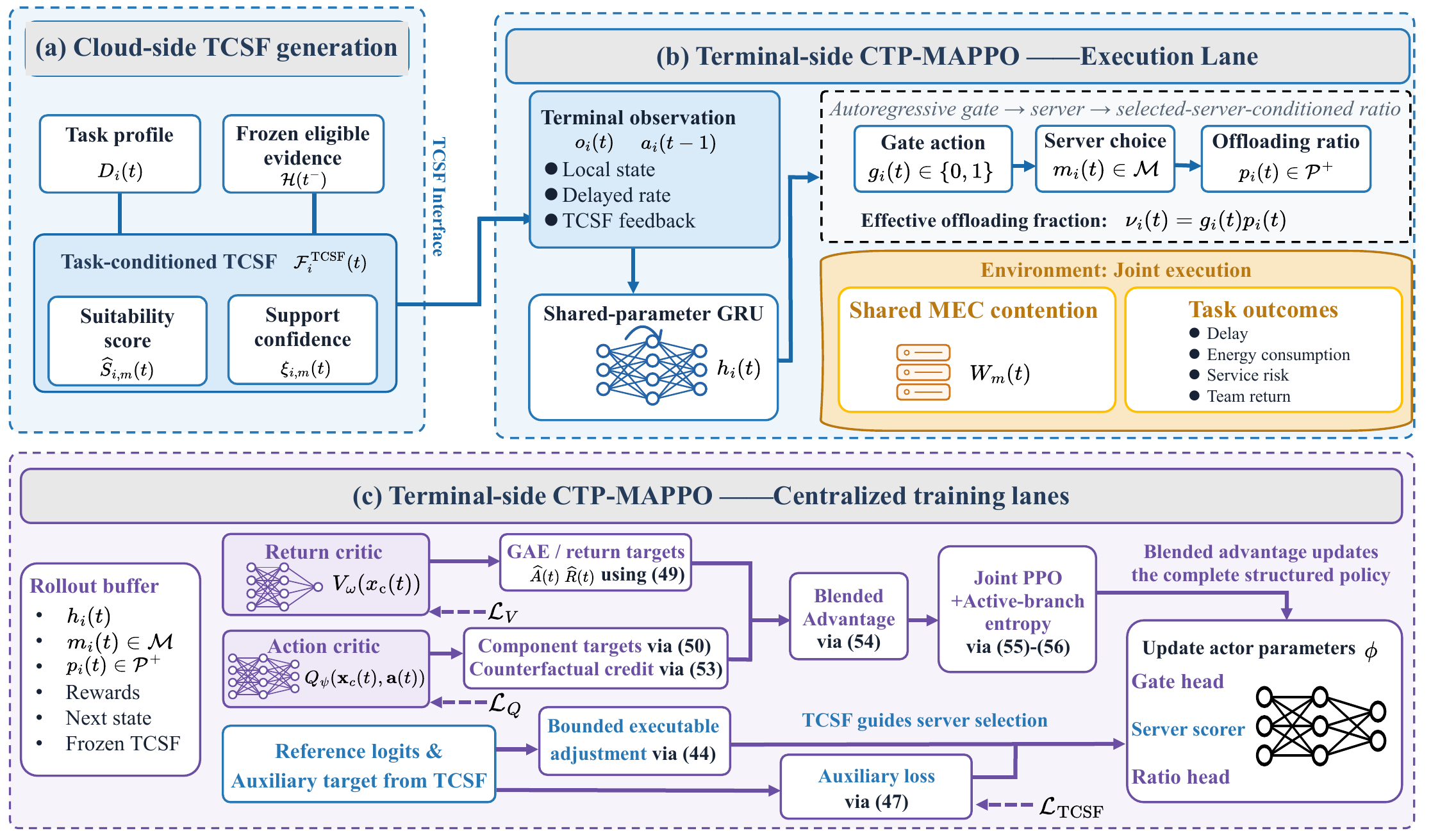}
\caption{Architecture of the proposed TCSF-guided CTP-MAPPO.}
\label{fig:tcsf_generation}
\end{figure*}

\subsection{Delayed Evidence and Support Confidence}
When terminal i selects server m at slot t, the resulting service record $r_{i,m}(t)$ is defined as follows:
\begin{equation}
r_{i,m}(t)
=
\left(
D_i(t),
\mathbf z_{i,m_i(t)}(t),
t
\right).
\end{equation}
The eligible server-specific history is $\mathcal H_m(t^-)= \{r_{j,m}(\ell)\in\mathcal H(t^-): j\in\mathcal N,\ \ell<t\}$.

Because historical trust becomes less informative with age \cite{huang2026crossarea,yang2025dynamictrust}, TCSF weights each eligible record jointly by task similarity and temporal freshness. We therefore define a separable task-relevance and age-decay kernel $\omega_{i,r}^{(k)}(t)$ for each service dimension $k\in\{\mathrm{con},\mathrm{fid},\mathrm{hon}\}$, which is
\begin{equation}
\omega_{i,r}^{(k)}(t)
=
\exp\!\left[
-\frac{\beta_k
\left(
1-s(\mathbf q_i(t),\mathbf q_r)
\right)}
{\tau_{\mathrm{mem}}}
-\lambda_k(t-\ell_r)
\right],
\end{equation}
where \(\mathbf q_r\) is the normalized task descriptor, and \(s(\cdot,\cdot)\) denotes the cosine similarity used in (\ref{eq:pref_similarity}). The parameter \(\tau_{\mathrm{mem}}>0\) controls the sensitivity of historical evidence weights to task-profile similarity, while \(\beta_k\in[0,1]\) and \(\lambda_k\geq0\) regulate task relevance and temporal decay for service dimension \(k\).

To avoid an unstable estimate when only a few eligible records are available, we regularize the weighted historical estimate with a dimension-specific cold-start prior as follows
\begin{equation}
\widehat z_{i,m,k}(t^-)
=
\frac{
\nu_k z_{0,k}
+
\displaystyle
\sum_{r\in\mathcal H_m(t^-)}
\omega_{i,r}^{(k)}(t)z_{r,k}
}{
\nu_k
+
\displaystyle
\sum_{r\in\mathcal H_m(t^-)}
\omega_{i,r}^{(k)}(t)
},
\end{equation}
where $z_{0,k}$ is a neutral cold-start estimate and $\nu_k$ acts as its pseudo-count. 

To quantify evidence sufficiency and freshness\cite{yang2025dynamictrust}, we define the effective sample size $n_{i,m,k}^{\mathrm{e}}(t)$ and weighted evidence age $\bar\Delta_{i,m,k}(t)$ as follows
\begin{subequations}\label{eq:evidence_support}
\begin{align}
n_{i,m,k}^{\rm e}(t)
&=
\frac{
\left(\sum_{r\in\mathcal H_m(t^-)}
\omega_{i,r}^{(k)}(t)\right)^2
}{
\sum_{r\in\mathcal H_m(t^-)}
[\omega_{i,r}^{(k)}(t)]^2
},
\label{eq:effective_sample_size}\\
\bar{\Delta}_{i,m,k}(t)
&=
\frac{
\sum_{r\in\mathcal H_m(t^-)}
\omega_{i,r}^{(k)}(t)(t-\ell_r)
}{
\sum_{r\in\mathcal H_m(t^-)}
\omega_{i,r}^{(k)}(t)
},
\label{eq:weighted_age}
\end{align}
\end{subequations}
where $n_{i,m,k}^{\rm e}(t)=c^{\mathrm{ev}}_{i,m,k}(t)=0$  when the relevant memory is empty and omit the weighted-age computation.
The dimension-specific evidence-support factor $ c_{i,m,k}^{\mathrm{ev}}(t)$ is then
\begin{equation}\label{eq:evidence_confidence}
c_{i,m,k}^{\rm ev}(t)
=
\frac{n_{i,m,k}^{\rm e}(t)}
{n_{i,m,k}^{\rm e}(t)+n_{0,k}}
\exp\!\left[-\eta_k\bar{\Delta}_{i,m,k}(t)\right],
\end{equation}
where $n_{0,k}>0$ controls sensitivity to evidence sufficiency and $\eta_k\geq0$ controls age decay. $c_{i,m,k}^{\mathrm{ev}}(t)=0$ means no relevant record exists. Effective sample size and weighted evidence age additionally qualify confidence in the weighted service estimate.
The server-wise delayed evidence vector $\widehat{\mathbf z}_{i,m}(t^-)$ is
\begin{equation}
\widehat{\mathbf z}_{i,m}(t^-)
=
\left[
\widehat z_{i,m,\mathrm{con}}(t^-),
\widehat z_{i,m,\mathrm{fid}}(t^-),
\widehat z_{i,m,\mathrm{hon}}(t^-)
\right]^{\mathrm T}.
\end{equation}

Multi-factor edge trust studies motivate aggregating heterogeneous service evidence according to context-dependent importance \cite{cheng2025mfte}.
Accordingly, TCSF computes service suitability as a task-preference-weighted estimate. Support confidence is computed separately. We first aggregate dimension-specific evidence confidence using a preference-weighted geometric mean and then combine the result with task-mapping confidence.
TCSF interface returns the task-conditioned suitability $\hat{S}_{i,m}(t)$ and support confidence $\xi_{i,m}(t)$, which are
\begin{subequations}\label{eq:tcsf_output}
\begin{align}
\hat{S}_{i,m}(t)
&=
\boldsymbol\mu_i^{\mathsf T}(t)
\hat{\mathbf z}_{i,m}(t^-),
\label{eq:tcsf_score}\\
\xi_{i,m}(t)
&=
c_i^{\rm map}(t)
\exp\!\left[
\sum_{k\in\mathcal K_{\rm svc}}
\mu_{i,k}(t)
\log \tilde c_{i,m,k}^{\rm ev}(t)
\right],
\label{eq:tcsf_confidence}
\end{align}
\end{subequations}
where $\widetilde c_{i,m,k}^{\mathrm{ev}}(t) =\max\left\{c_{i,m,k}^{\mathrm{ev}}(t),\epsilon_c\right\}$ and $\epsilon_c>0$ is used only for logarithm evaluation when eligible evidence exists. If server $m$ has no eligible evidence, its TCSF support confidence is defined as zero.

To prevent same-slot information leakage, all terminals in slot $t$ receive TCSF generated from the same frozen eligible memory $\mathcal H(t^-)$, which is given by
\begin{equation}\label{eq:frozen_memory}
\mathcal H(t^-)
=
\{r\in\mathcal B(t):\ell_r\le t-\delta_H\},
\end{equation}
where $\mathcal B(t)$ denotes the complete cloud-side archive available after slot $t-1$ and $\delta_H\geq1$ is the service-evidence delay.

After joint execution, the selected-server evidence
$\mathcal E_t=
\{(i,m_i(t),D_i(t),\mathbf z_{i,m_i(t)}(t)): i\in\mathcal N,\ g_i(t)=1\}$
is appended to the archive. The archive is updated as
\begin{subequations}\label{eq:archive_update}
\begin{align}
\mathcal B(t+1)
&=
\mathcal B(t)\cup\mathcal E_t,
\label{eq:archive_update1}\\
\mathcal H((t+1)^-)
&=
\{r\in\mathcal B(t+1):\ell_r\le t+1-\delta_H\}.
\label{eq:archive_update2}
\end{align}
\end{subequations}
The post-execution evidence is observed only for selected servers and the resulting memory is policy-dependent rather than an unbiased sample of all server outcomes \cite{lee2024adaptive_ope}. Accordingly, TCSF support confidence characterizes the relevance, sufficiency, and freshness of available evidence without correcting for selection-induced sampling bias. The frozen-memory protocol further ensures that current execution outcomes cannot influence same-slot decisions.

\section{Terminal-Side CTP-MAPPO for TCSF-Guided Cooperative Trustworthy Offloading}
\label{sec:drl_offloading}

Under shared MEC contention, finite server capacity couples terminals through unobserved same-slot workload, while each terminal relies on its local history and delayed service information. We therefore model $\mathrm{P1}$ as a cooperative Dec-POMDP and adopt centralized training with decentralized execution (CTDE) on a recurrent MAPPO backbone, which is presented in this section.

\subsection{Recurrent Autoregressive Offloading Policy}
The global state comprises terminal task states, wireless conditions, hidden MEC capacities, service conditions, and cloud-side evidence memory.
Before each decision, terminal $i$ has access to the previous-slot uplink-rate estimates for all candidate servers, denoted by $\mathbf R_i(t-1)=[R_{i,1}(t-1),\ldots,R_{i,M}(t-1)]^{\mathsf T}$. The terminal-visible observation $o_i(t)$ and local action–observation history $\mathcal I_i(t)$ are given by
\begin{equation}
o_i(t)
=
\left[
D_i(t),
\boldsymbol{\chi}_i,
\mathbf R_i(t-1),
\mathcal F_i^{\mathrm{TCSF}}(t)
\right].
\end{equation}
\begin{equation}
\mathcal I_i(t)
=
\left(
o_i(1),a_i(1),\ldots,
o_i(t-1),a_i(t-1),o_i(t)
\right).
\end{equation}
A shared-parameter GRU encodes each terminal's action--observation history while maintaining terminal-specific hidden states, which is given by
\begin{equation}
h_i(t)
=
\operatorname{GRU}_{\phi_h}
\left(
h_i(t-1),
[
\mathcal N_o(o_i(t)),
e_a(a_i(t-1))
]
\right),
\label{statelatent}
\end{equation}
where $\mathcal N_o(\cdot)$ denotes feature-wise normalization and ${e}_a(\cdot)$ is an embedding of the previous action.

The executable local action ${\boldsymbol a}_i(t)$ is
\begin{equation}\label{eq:valid_action}
a_i(t)\in
\mathcal A_i
=
\{a_i^{\rm l}\}
\cup
\bigl(\mathcal M\times\mathcal P^+\bigr),
\end{equation}
where $a_i^{\rm l}$ corresponds to $g_i(t)=0$, whereas $(m_i(t),p_i(t))\in\mathcal M\times\mathcal P^+$ is active only when $g_i(t)=1$.

After the joint terminal action is executed, the cooperative reward $R(t)$ is given by
\begin{equation}
R(t)
=
-\frac{1}{N}
\sum_{i\in\mathcal N}
C_i(t),
\end{equation}
where $C_i(t)$ is defined in (\ref{eq:trustworthy_cost}).

For each candidate server $m$, terminal $i$ constructs the server-specific context $\mathbf x_{i,m}^{\mathrm{s}}(t)$, which is
\begin{equation}
\mathbf x_{i,m}^{\mathrm{s}}(t)
=
\left[
h_i(t),
\mathbf e_m,
\mathbf R_i(t-1),
\hat{S}_{i,m}(t),
\xi_{i,m}(t)
\right],
\end{equation}
where $\mathbf e_m$ is a trainable server embedding and $\mathcal X_i^{\mathrm{s}} (t)=\{x_{i,m}^{\mathrm{s}}(t)\}_{m\in\mathcal M}$.
The recurrent state incorporates the current task profile through the terminal observation, while each server context receives its pre-decision suitability score and support confidence.
Because server and ratio decisions are conditionally valid only on the MEC branch, we use a structured autoregressive factorization consistent with hybrid-action offloading \cite{wang2025hybridmec,nasir2026relto}. For compactness, define the conditional MEC-branch distribution as
\begin{equation}
\pi_{\phi}^{\mathrm{o}}(m,p\mid t)
=
\pi_{i,\phi}^{m,\mathrm{e}}(m\mid t)
\pi_{\phi_p}
(p\mid\mathbf{x}_{i,m}^{\mathrm{s}}(t)),
\end{equation}
where $\pi_{i,\phi}^{m,\mathrm{e}}$ denotes the executable server-selection distribution obtained through the bounded TCSF-guided adjustment.
Following the conditional validity of the gate–server–ratio action, the executable policy is factorized as
\begin{equation}
\label{eq:factorized_ctp_policy}
\pi_\phi(a_i(t))
=
\begin{cases}
\pi_{\phi_g}
\big(0\mid h_i(t)\big),
& g_i(t)=0,
\\[0.5mm]
\pi_{\phi_g}
\big(1\mid h_i(t)\big)
\pi_{\phi}^{\mathrm{o}}
\big(m,p\mid t\big),
& g_i(t)=1,
\end{cases}
\end{equation}
Its active-branch log-probability $\ell_i^{\pi}(t;\phi)$ is given by
\begin{align}
\ell_i^{\pi}(t;\phi)
={}&
\log \pi_{\phi_g}
\left(
g_i(t)\mid h_i(t)
\right)
\nonumber\\
&+
g_i(t)
\Big[
\log\pi_{i,\phi}^{m,\mathrm{e}}(m_i(t)\mid t)
\nonumber\\
&\hspace{17mm}+
\log \pi_{\phi_p}
\left(
p_i(t)\mid
\mathbf{x}_{i,m_i(t)}^{\mathrm{s}}(t)
\right)
\Big].
\label{eq:active_branch_logprob}
\end{align}
This yields one likelihood for each executable action while avoiding a flat $M|\mathcal P^+|$ server--ratio output layer.

\begin{algorithm}[t]
\caption{Recurrent CTP-MAPPO Training}
\label{alg:ctp_mappo}
\begin{algorithmic}[1]
\STATE \textbf{Input:} actor $\pi_{\phi}$, return critic $V_{\omega}$,
action critic $Q_{\psi}$, service archive $\mathcal B$,
and TCSF generator;
\STATE \textbf{Output:} trained decentralized actor $\pi_{\phi}$;

\FOR{each training iteration $u$}
    \STATE Set $\phi_{\mathrm{old}}\leftarrow\phi$ and
    $\omega_{\mathrm{roll}}\leftarrow\omega$; clear the rollout buffer;

    \FOR{each rollout episode and slot $t$}
        \STATE Freeze $\mathcal H(t^-)$ and generate TCSF for all terminals;

        \FOR{each terminal $i\in\mathcal N$}
            \STATE Update $\mathbf h_i^{\mathrm{roll}}(t)$ and construct the executable server distribution via (43)--(44). Sample $a_i(t)\sim\pi_{\phi_{\mathrm{old}}}$ and store the complete action log-probability with rollout-fixed TCSF quantities;
        \ENDFOR

        \STATE Execute the joint action $\mathbf a(t)$. Compute team reward
        $R(t)$ and immediate component target
        $\mathbf y^{Q}(t)$;
        \STATE Store centralized critic inputs, executed joint actions, and
        action-component targets;
        \STATE Batch-update the service archive using selected-server evidence;
    \ENDFOR

    \STATE Compute team GAE and return targets using \eqref{eq:gae};

    \STATE Fit the action critic using $\mathcal L_Q$ in
    \eqref{eq:action_critic};
    \STATE Evaluate $\mathrm{EV}_{Q}$ and
    $\kappa_{\mathrm{cf}}$ using \eqref{eq:cf_reliability};

    \STATE Enumerate valid local counterfactual actions and compute
    $A_i^{\mathrm{cf}}(t)$ and $\widetilde A_i(t)$ using
    \eqref{eq:counterfactual_credit}--\eqref{eq:blended_advantage};

    \FOR{each PPO epoch and each recurrent-sequence minibatch}
        \STATE Reconstruct recurrent actor states. Recompute (\ref{eq:executable-server}) with detached adjustment. Evaluate the clipped PPO surrogate and active-branch entropy.
        \STATE Rebuild the detached TCSF auxiliary path;
        \STATE Update $\phi$ using $\mathcal L_{\pi}$ and
        update $\omega$ using $\mathcal L_V$;
    \ENDFOR
\ENDFOR
\end{algorithmic}
\end{algorithm}

\subsection{TCSF Guidance for Server Selection}

TCSF guides server selection through two complementary mechanisms, which are a confidence-qualified reference prior for auxiliary training and a bounded adjustment of the
executable server distribution. For terminal $i$, the reference logits and normalized prior are
\begin{subequations}\label{eq:tcsf-guidance}
\begin{align}
u_{i,m}(t)
&=\frac{\xi_{i,m}(t)
[\widehat S_{i,m}(t)-\Gamma_0]}
{\tau_{\Gamma}},
\label{eq:tcsf-logit}\\
q_i(m\mid t)
&=\frac{\exp(u_{i,m}(t))}
{\sum_{k\in\mathcal M}\exp(u_{i,k}(t))},
\label{eq:tcsf-prior}
\end{align}
\end{subequations}
where $\Gamma_0\in[0,1]$ is a fixed reference suitability level and $\tau_{\Gamma}>0$ controls the prior concentration. The distribution $q_i(\cdot\mid t)$ is used as an
auxiliary training target, while the same reference logits guide the bounded adjustment during execution.

Beyond auxiliary training, TCSF guides executable server selection through bounded logit adjustment.
Let $b_{i,m}(t)=f_{\phi_m}(\mathbf{x}_{i,m}^{s}(t))$ denote the raw server logit. Starting from $\Delta_{i,m}^{(0)}(t)=0$, each update $\Delta_{i,m}^{(j+1)}(t)$ adds a step of size $\eta_{\mathrm{adj}}$ toward the deviation of $u_{i,m}(t)$ from its probability-weighted mean under the current adjusted softmax distribution,
followed by clipping to $[-\epsilon_{\mathrm{adj}},\epsilon_{\mathrm{adj}}]$.
After $J$ iterations, the executable server
distribution is
\begin{equation}
\label{eq:executable-server}
\pi_{i,\phi}^{m,e}(m\mid t)
=\operatorname{softmax}_{m}
\Bigl[
b_{i,m}(t)+
\operatorname{sg}(\Delta_{i,m}^{(J)}(t))
\Bigr].
\end{equation}
The bounded adjustment incorporates task-conditioned suitability and evidence support while limiting deviations from the learned server logits. It affects only server selection and is used for both action sampling and likelihood evaluation in (\ref{eq:active_branch_logprob}), with the adjustment detached during backpropagation.

The effective support of the TCSF prior is defined by
\begin{equation}\label{eq:tcsf-effective-support}
\bar\xi_i(t)=
\sum_{m\in\mathcal M}
q_i(m\mid t)\xi_{i,m}(t).
\end{equation}
During PPO updates, the auxiliary loss is weighted by the rollout-fixed behavior-policy MEC probability
$w_i^{\mathrm{MEC}}(t)=
\operatorname{sg}[
\pi_{\phi_{\mathrm{old}}}^{g}
(1\mid\mathbf h_i^{\mathrm{roll}}(t))]$.
The values $q_i(\cdot\mid t)$, $\bar\xi_i(t)$, and $w_i^{\mathrm{MEC}}(t)$ are stored during rollout and held fixed over the subsequent PPO epochs.

To prevent auxiliary-loss gradients from propagating into the recurrent and gate branches, we reconstruct the server contexts using detached rollout hidden states.
Denote these contexts by $\widetilde{\mathbf x}_{i,m}^{a}(t)$ and their collection by $\widetilde{\mathcal X}_i^{a}(t)$.
The auxiliary server distribution is
\begin{equation}\label{eq:tcsf-aux-policy}
\widetilde\pi_{\phi}^{m}
(m\mid\widetilde{\mathcal X}_i^{a}(t))
=
\frac{
\exp\bigl(
f_{\phi_m}(
\widetilde{\mathbf x}_{i,m}^{a}(t))
\bigr)}
{
\sum_{k\in\mathcal M}
\exp\bigl(
f_{\phi_m}(
\widetilde{\mathbf x}_{i,k}^{a}(t))
\bigr)}.
\end{equation}
The confidence-qualified auxiliary regularizer is
\begin{equation}\label{eq:tcsf-aux-loss}
\begin{aligned}
\mathcal L_{\mathrm{TCSF}}
&=-\lambda_{\mathrm{TCSF}}\,
\mathbb E_{i,t}
\Bigl[
w_i^{\mathrm{MEC}}(t)\bar\xi_i(t)\\
&\quad\times
\sum_{m\in\mathcal M}
q_i(m\mid t)
\log\widetilde\pi_{\phi}^{m}
(m\mid\widetilde{\mathcal X}_i^{a}(t))
\Bigr].
\end{aligned}
\end{equation}
Because the rollout hidden states, reference targets, and behavior-policy MEC weights are detached, $\mathcal L_{\mathrm{TCSF}}$ updates the server scorer and server
embeddings without directly updating the recurrent or gate branches. The cooperative return remains the primary optimization signal.

\subsection{Centralized Return and Reliability-Qualified Action Credit}

To evaluate counterfactual local actions under shared MEC contention, we hold the other terminals' actions fixed and use a permutation-invariant centralized critic input, which is
\begin{equation}
\label{eq:centralized_critic_state}
\begin{aligned}
\mathbf x_c(t)=\Big[
&\frac{1}{N}\sum_{i\in\mathcal N}
\operatorname{sg}\!\left[h_i(t)\right],
\operatorname{MaxPool}_{i\in\mathcal N}
\operatorname{sg}\!\left[h_i(t)\right]
\Big].
\end{aligned}
\end{equation}

Let $v(t)=V_{\omega_{\rm roll}}(\mathbf x_c(t))$. The centralized return critic uses generalized advantage estimation (GAE) to capture long-horizon cooperative effects~\cite{schulman2016gae }, which is given by
\begin{subequations}\label{eq:gae}
\begin{align}
\delta(t)
&= R(t)
 + \gamma b^{\mathrm{cont}}(t)v(t+1)-v(t),
\label{eq:td_residual}\\
\hat{A}(t)
&= \delta(t)
 + \gamma\lambda_{\mathrm{GAE}}
 b^{\mathrm{cont}}(t)\widehat{A}(t+1),
\label{eq:gae_advantage}\\
\hat R(t)
&=
\hat A(t)+v(t),
\label{eq:return_target}
\end{align}
\end{subequations}
where $b^{\mathrm{cont}}(t)$ masks episode boundaries and $\gamma$ represents the discount factor.
Because team GAE does not isolate individual immediate contributions, a training-only action critic is introduced to predict the latency--energy--risk component target \cite{schulman2016gae}. Discounted returns are used as a learning surrogate for the finite-horizon cost objective in (\ref{problem}).
To preserve the latency–energy–service-risk decomposition of \eqref{eq:trustworthy_cost}, the action critic is trained on the immediate component target
\begin{subequations}\label{eq:action_target}
\begin{align}
\mathbf y^{Q}(t)
&=
-\frac{1}{N}
\sum_{i\in\mathcal N}
\begin{bmatrix}
\beta_\tau\bar T_i(t)
+\omega_\tau[\bar T_i(t)-1]^+\\
\beta_e\bar E_i(t)
+\omega_e[\bar E_i(t)-1]^+\\
\beta_\Phi\Phi_i(t)
\end{bmatrix},
\label{eq:component_target}\\
R(t)
&=
\mathbf 1^{\mathsf T}\mathbf y^{Q}(t).
\label{eq:team_reward_from_components}
\end{align}
\end{subequations}

Given $\mathbf x_c(t)$ and the executed joint action $\mathbf a(t)$, the
action critic predicts the immediate reward components. Its regression loss
and scalar action score are
\begin{subequations}\label{eq:action_critic}
\begin{align}
\hat{\mathbf y}^{Q}_\psi(t)
&=
f_\psi^{Q}(\mathbf x_c(t),\mathbf a(t)),
\label{eq:action_critic_output}\\
\mathcal L_{Q}(\psi)
&=
\mathbb E_t
\!\left[
\left\|
\hat{\mathbf y}^{Q}_\psi(t)
-\mathbf y^{Q}(t)
\right\|_2^2
\right],
\label{eq:action_critic_loss}\\
Q_\psi(\mathbf x_c(t),\mathbf a(t))
&=
\mathbf 1^{\mathsf T}
\hat{\mathbf y}^{Q}_\psi(t).
\label{eq:action_score}
\end{align}
\end{subequations}
Thus, $Q_{\psi}$ scores the immediate complete action, while $V_\omega$ and team GAE estimate long-horizon returns.

Because inaccurate counterfactual estimates may introduce noisy credit, the action critic is activated only after a warm-up period and when it adequately fits observed immediate team rewards. We use rollout explained variance to assess this prediction fit and define the activation indicator as follows.
\begin{subequations}\label{eq:cf_reliability}
\begin{align}
{\rm EV}_{Q}
&=
1-
\frac{
\operatorname{Var}_t[
R(t)
-
Q_\psi(\mathbf x_c(t),\mathbf a(t))]
}{
\operatorname{Var}_t[R(t)]
+\epsilon_{\rm EV}
},
\label{eq:explained_variance}\\
\kappa_{\rm cf}
&=
\mathbb I\{u\ge U_{\rm warm}\}
\mathbb I\{{\rm EV}_{Q}\ge\eta_{\rm EV}\},
\label{eq:cf_activation}
\end{align}
\end{subequations}
where $\operatorname{Var}_t[\cdot]$ is the sample variance, $u$ is the training iteration and $\epsilon_{\mathrm{EV}}$ is a numerical stabilizer. This criterion provides a prediction-quality gate based on executed actions rather than a direct guarantee of counterfactual accuracy for unexecuted alternatives.

Counterfactual credit is activated only after warm-up and when $\mathrm{EV}_{Q}\ge\eta_{\mathrm{EV}}$. Then,
\begin{subequations}\label{eq:counterfactual_credit}
\begin{align}
B_i^{\rm cf}(t)
&=
\sum_{a_i'\in\mathcal A_i}
\pi_{\phi_{\rm old}}(a_i'\mid I_i(t))
Q_\psi
\!\left(
\mathbf x_c(t),(a_i',\mathbf a_{-i}(t))
\right),
\label{eq:cf_baseline}\\
A_i^{\rm cf}(t)
&=
Q_\psi(\mathbf x_c(t),\mathbf a(t))
-B_i^{\rm cf}(t).
\label{eq:cf_advantage}
\end{align}
\end{subequations}
The actor uses the final policy advantage, which is
\begin{equation}
\label{eq:blended_advantage}
\widetilde A_i(t)
=
\operatorname{Norm}\!\left(\widehat A(t)\right)
+
\kappa_{\mathrm{cf}}\beta_{\mathrm{cf}}
\operatorname{Norm}\!\left(A_i^{\mathrm{cf}}(t)\right),
\end{equation}
where $\operatorname{Norm}(\cdot)$ is rollout-wise normalization. When $\kappa_{\mathrm{cf}}=0$, the policy advantage reduces to normalized team GAE.

During PPO updates, the bounded tilt is recomputed from current logits but treated as constant in backpropagation, yielding a stop-tilt surrogate gradient.
The policy advantage is $\widetilde A_i(t)$ in \eqref{eq:blended_advantage}. Active-branch entropy is defined as
\begin{equation}
\label{eq:branch_entropy}
\begin{aligned}
\widehat{\mathcal H}_i^{\mathrm{branch}}(t)
={}&
\mathcal H
\left(
\pi_{\phi_g}(\cdot\mid h_i(t))
\right)                                                     \\
&+
g_i(t)
\Big[
\mathcal H
\left(
\pi_{i,\phi}^{m,\mathrm{e}}(\cdot\mid t)
\right)                                                     \\
&\hspace{13mm}+
\mathcal H
\left(
\pi_{\phi_p}
(\cdot\mid\mathbf x_{i,m_i(t)}^{\mathrm{s}}(t))
\right)
\Big].
\end{aligned}
\end{equation}

Let $\mathcal L_{\mathrm{clip}}$ denote the standard clipped PPO surrogate loss evaluated using $r_i(t;\phi)=
\exp\bigl(
\ell_i^\pi(t;\phi)
-\ell_i^\pi(t;\phi_{\mathrm{old}})
\bigr)
,$
where $\ell_i^\pi$ is the log-probability of the complete executable action defined in (\ref{eq:active_branch_logprob}).
The bounded adjustment is included in the forward probability evaluation, whereas its adjustment term is detached during backpropagation.
The actor and return critic are optimized as
\begin{subequations}\label{eq:training_objectives}
\begin{align}
\mathcal L_{\pi}
&=
\mathcal L_{\rm clip}
-
0.01
\mathbb E_{i,t}
[\mathcal H_i^{\rm branch}(t)]
+
\mathcal L_{\rm TCSF},
\label{eq:actor_objective}\\
\mathcal L_V
&=
0.5
\mathbb E_t
\!\left[
\left(
V_\omega(\mathbf x_c(t))-\hat R(t)
\right)^2
\right].
\label{eq:value_objective}
\end{align}
\end{subequations}
The action critic is optimized separately using \eqref{eq:action_critic} and is discarded during decentralized execution.

\subsection{Training Procedure and Complexity}

Algorithm~\ref{alg:ctp_mappo} summarizes training. The centralized critics, counterfactual enumeration, and TCSF auxiliary regularization are training-only. Decentralized execution uses the recurrent actor with bounded server-distribution adjustment.

We characterize CTP-MAPPO at the module level while distinguishing decentralized inference from training-only computation \cite{xu2025secure_iotj}. Consistent with recurrent control under partial observability \cite{ni2022recurrent_pomdp} and structured hybrid-action offloading \cite{Wang2024HybridPPO}, \cite{wang2025hybridmec}, the dominant costs are decomposed into recurrent-state updates, server-wise scoring, active gate–server–ratio head evaluation, and counterfactual action-critic evaluations.

Let $K_p=|\mathcal P^+|$. For $N$ terminals, the actor complexity is
\begin{equation}
\mathcal O\!\left(
N\left[
C_{\mathrm{GRU}}+MC_{\mathrm{s}}
+C_g+C_p(K_p)+JM
\right]\right),
\label{eq:actor_complexity}
\end{equation}
where $M$ is the number of server-context evaluations, $C_{\mathrm{GRU}}$ and $C_{\mathrm{s}}$ denote the costs of one recurrent-state update and one server-context evaluation, respectively, while $C_g$ and $C_p(K_p)$ represent the gate- and ratio-head costs.

The local action space contains one local action and $MK_p$ server--ratio combinations. Exact counterfactual enumeration therefore requires $1+MK_p$ action-critic evaluations per terminal, with training-only complexity $\mathcal{O}\bigl(N(1+MK_p)C_Q\bigr)$, where $C_Q$ denotes one action-critic evaluation.

Let $L_{\mathrm{r}}$ denote the number of reference task profiles in the fixed codebook. With direct archive scanning, the cloud-side TCSF generation complexity is
\begin{equation}
\label{eq:tcsf_complexity}
\mathcal O\left(
N\left[
L_{\mathrm{r}}d_q+
|\mathcal K_{\mathrm{svc}}|d_q
\sum_{m\in\mathcal M}
|\mathcal H_m(t^-)|
\right]
\right),
\end{equation}
where $d_q$ is the task-profile dimension. Counterfactual enumeration incurs no decentralized execution overhead, while cloud-side evidence processing and terminal-side distribution adjustment contribute separately to online computation.

\begin{table}[t]
\caption{Core Environment and Standard Learning Parameters.}
\label{tab:simulation_parameters}
\centering
\footnotesize
\renewcommand{\arraystretch}{1.08}
\setlength{\tabcolsep}{2.6pt}

\begin{tabular}{@{}
L{0.42\columnwidth}
L{0.18\columnwidth}
L{0.35\columnwidth}
@{}}
\toprule
\textbf{Parameter} & \textbf{Symbol} & \textbf{Setting} \\
\midrule

\multicolumn{3}{@{}l}{\textit{MEC environment}}\\[-3mm]
\\
\hline

Task size / CPU cycles per bit
& $d_i(t),c_i(t)$
& $[5{\times}10^5,3{\times}10^6]$ bits /
$[500,1500]$
\\

Bandwidth / transmit power
& $B,P_i$
& $1$ MHz / $0.2$ W
\\

Noise / mean channel gain
& $\sigma^2,\mathbb E[h_{i,m}]$
& $10^{-13}$ W / $10^{-8}$
\\

Terminal / MEC CPU
& $f_i^{\mathrm{l}},F_m$
& $1$ GHz / $[4,9]$ GHz
\\

Latency / energy budget
& $\tau_i^{\max},e_i^{\max}$
& $[0.4,2.0]$ s /
$[0.05,0.8]$ J
\\

Positive offloading ratios
& $\mathcal P^+$
& $\{0.1,0.2,\ldots,1.0\}$
\\

\midrule
\multicolumn{3}{@{}l}{\textit{CTP-MAPPO learning}}\\[-3mm]
\\
\hline

GRU / server embedding
& $d_h,d_e$
& $128/16$
\\

Actor / return / action-critic LR
& $\eta_\phi,\eta_\omega,\eta_\psi$
& $1{\times}10^{-4}$ / $3{\times}10^{-4}$ / $3{\times}10^{-4}$
\\

Discount / GAE factor
& $\gamma,\lambda_{\mathrm{GAE}}$
& $0.99/0.95$
\\

PPO clip / epochs
& $\epsilon_{\mathrm{PPO}},E_{\mathrm{PPO}}$
& $0.20/4$
\\

Rollout / sequence length
& $T_{\mathrm{roll}},L_{\mathrm{seq}}$
& $100/8$
\\

\bottomrule
\end{tabular}

\end{table}

\section{Simulation Results and Analysis}
\label{sec:simulation}
We evaluate TCSF information validity, guidance configurations, counterfactual credit, external trust-aware baselines, and runtime overhead.

\subsection{Simulation Setup and Evaluation Metrics}
Simulations use $N=4$ terminals and $M=5$ MEC servers. Orthogonal uplinks isolate shared MEC contention
from radio interference, so terminals are coupled through their selected servers and offloaded computing workloads \cite{gao2024largeScaleMARLMEC, ji2024semantic_twc}. The task-size, communication, computation, and MEC-capacity ranges are selected within representative regimes commonly used in recent multi-user offloading studies \cite{li2025mappo_mec,wang2025hybridmec}. The standard task, wireless, computing, and learning parameters are summarized in Table~\ref{tab:simulation_parameters}. For TCSF construction, we retrieve $K=3$ reference profiles with $\tau_{\rm ret}=\tau_{\rm mem}=0.30$. The TCSF reference prior uses $\tau_\Gamma=0.25$, while its auxiliary regularization is weighted by $\lambda_{\mathrm{TCSF}}=0.05$. Counterfactual credit uses $\beta_{\rm cf}=0.20$ after $U_{\rm warm}=5$ training iterations, subject to the reliability condition in (\ref{eq:cf_activation}). The MAPPO hyperparameters follow standard recurrent policy optimization \cite{ni2022recurrent_pomdp,schulman2016gae} and structured-action offloading \cite{Huang2024JSAC}.

We assess TCSF information quality using cross-server Spearman rank correlation, a widely adopted measure of ranking consistency \cite{Chen2026CorrelationSurface}. For each test task, the correlation measures the
agreement between predicted TCSF suitability scores and an evaluator-only task-conditioned service reference. The reference is constructed from nominal service profiles under the same task preference. The controlled service testbed contains four representative task profiles and five servers with different continuity, fidelity, honesty, or mixed service characteristics \cite{Chen2026Continuity, Wang2025Honesty}.

To quantify realized service quality, we define the workload- and sensitivity-weighted realized suitability $S_e$ for evaluation episode $e$ as
\begin{equation}
S_e =
\frac{
\displaystyle\sum_{(i,t)\in\mathcal O_e}
\rho_i(t)w_{i,m_i(t)}(t)
S_{i,m_i(t)}(t)
}{
\displaystyle\sum_{(i,t)\in\mathcal O_e}
\rho_i(t)w_{i,m_i(t)}(t)
},
\label{eq:weighted_realized_suitability}
\end{equation}
where $\mathcal O_e$ contains the offloaded terminal--slot pairs. This metric aggregates the post-execution suitability in (\ref{eq:suitability}) over the workload actually offloaded by each policy, with higher values indicating better realized service suitability. 
Under the same evaluation setting, the aggregate cost is
\begin{equation}
\label{eq:evaluation_cost}
C_e =
\sum_{t=1}^{T_e}
\sum_{i\in\mathcal N}
C_i(t),
\end{equation}
where $T_e$ denotes the number of evaluation slots in episode $e$. 
Evidence support is varied through the retained-record ratio $r_{\mathrm{ret}}\in\{10,25,50,100\}\%$,
service-evidence delay $\delta_H\in\{1,5,20,50\}$ slots, and additional age shift $\Delta_{\mathrm{age}}\in\{0,20,50,100\}$ slots. The high-, medium-,
and low-support regimes use $(r_{\rm ret},\delta_H,\Delta_{\rm age}) =(100\%,1,0)$, $(50\%,20,20)$, and $(10\%,50,100)$, respectively.

We conduct multi-seed evaluations to account for stochastic variability in simulation and policy learning \cite{Banerjee2025TrainingVariability}. Evaluation results are first aggregated within each independent seed and then reported as cross-seed means with two-sided 95\% Student-$t$ confidence intervals (CI). All method-specific parameters are fixed before multi-seed evaluation and shared across the corresponding ablations.

We compare the proposed CTP-MAPPO with the following \emph{benchmark schemes}:
\begin{itemize}
  \item \textbf{QoS-only MAPPO}\cite{li2025mappo_mec}: the same recurrent control backbone, action space, counterfactual-credit    configuration, and training budget, but no TCSF scores, confidence, or auxiliary prior.
  \item \textbf{MAPPO + TCSF obs.}: the TCSF suitability scores and confidence enter actor observations, without auxiliary server-prior regularization and executable server-distribution adjustment.
  \item \textbf{MAPPO + score-only prior}: TCSF suitability remains visible, whereas actor-side confidence and confidence qualification of the auxiliary prior are removed.
  \item \textbf{CTP-MAPPO w/o CF}: $\beta_{\rm cf}=0$, with the remaining architecture and training settings fixed.
  \item \textbf{TOVEC-adapted}\cite{huang2026tovec}: the historical node and service-trust guidance under the matched recurrent controller, action space, offloading objective, information delay, and budget. It does not use task-conditioned suitability or TCSF confidence.
\end{itemize}

\subsection{Information Validity of TCSF}
\begin{figure*}[!t]
\centering
\includegraphics[width=0.82\textwidth]{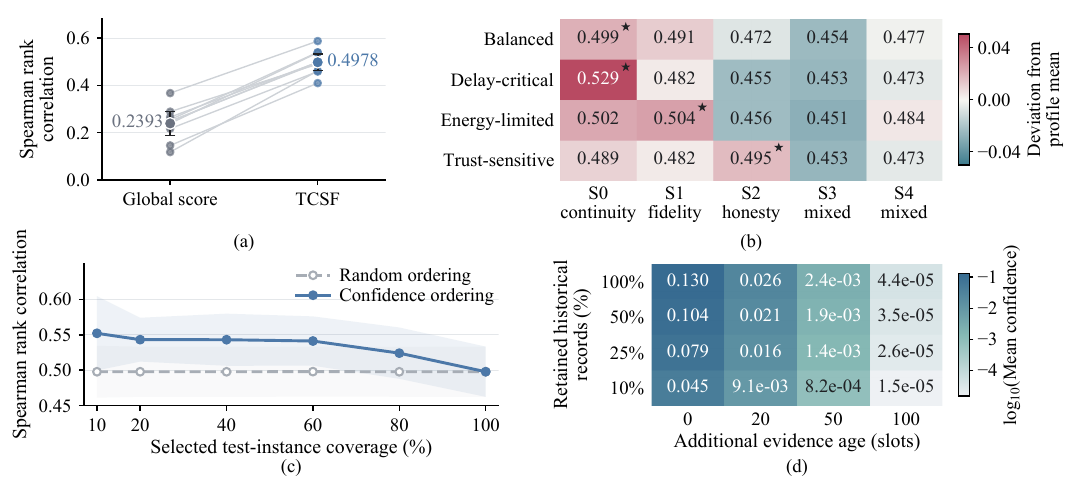}
\caption{\footnotesize
TCSF information validity under balanced server probing. (a) Seed-paired cross-server Spearman rank correlation. (b) Profile-mean TCSF suitability, with stars indicating agreement between predicted and evaluator-reference top servers. (c) Spearman rank correlation versus selected test-instance coverage under effective-support and random ordering. (d) Mean server-wise support confidence versus historical-record retention and additional evidence age. Error bars and shaded bands indicate 95\% confidence intervals where applicable. Panels (a)--(c) use ten simulator seeds, while (d) uses five.}
\label{fig:tcsf_validity}
\end{figure*}

\begin{figure*}[t]
\centering
\includegraphics[width=0.85\textwidth]{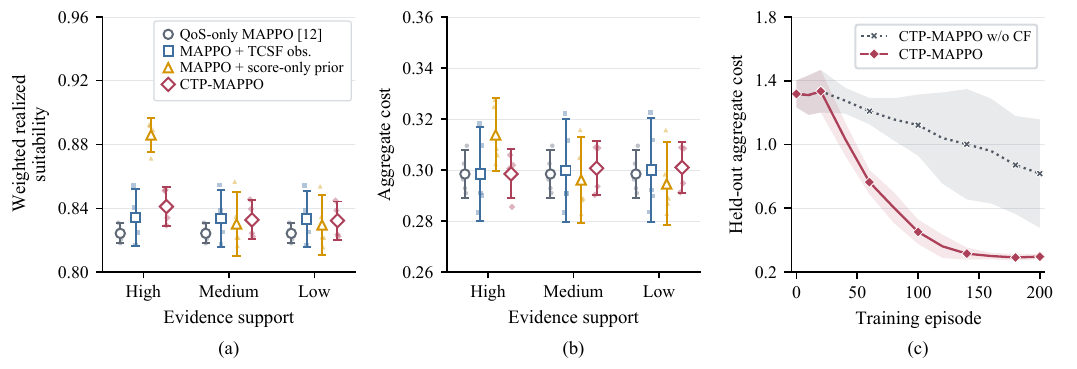}
\caption{\footnotesize
Guidance-configuration and counterfactual-credit comparisons. (a) Weighted realized suitability and (b) aggregate cost across evidence-support regimes after mixed-support training. Mean markers and vertical
error bars denote cross-seed means and 95\% confidence intervals, respectively. (c) Held-out aggregate-cost learning with and without counterfactual credit, where curves show
mean costs and shaded bands indicate 95\% confidence intervals. All panels use five independent training seeds.}
\label{fig:Ablation}
\end{figure*}

Fig.~\ref{fig:tcsf_validity}(a) compares task-conditioned TCSF with equal-weight global scoring under balanced server probing. Mean cross-server Spearman correlation increases from 0.2393 to 0.4978, a 108.0\% improvement. Top-server agreement also rises from 35.34\% to 56.01\%. In Fig.~\ref{fig:tcsf_validity}(b), the profile-mean preferred server changes from S0 for balanced and delay-critical tasks to S1 for energy-limited tasks and S2 for trust-sensitive tasks. These profile-dependent rankings reflect the task-to-service preference mapping and provide more informative server-suitability information
than global scoring.

Fig.~\ref{fig:tcsf_validity}(c) evaluates whether effective support can identify test instances with higher ranking agreement against the evaluator reference. At 10\% coverage, confidence ordering yields a mean Spearman correlation of 0.5521, compared with 0.4978 under random ordering. The paired improvement is 0.0543, with a 95\% CI of [0.0234, 0.0853]. Fig.~3(d) shows that reducing historical-record retention from 100\% to 10\% at zero additional age lowers mean server-wise confidence by 65.6\%, while an additional age shift of 100 slots reduces it to the order of $10^{-5}$.
These results show that support confidence tracks evidence sufficiency and freshness and helps identify test instances with more reliable server-suitability rankings.

\subsection{Control-Mechanism and Ablation Analysis}

Fig.~\ref{fig:Ablation}(a) and Fig.~\ref{fig:Ablation}(b) compare four guidance configurations evaluated across high-, medium-, and low-support regimes after mixed-support training. Under high support, CTP-MAPPO achieves lower aggregate cost than the score-only-prior configuration, with a paired reduction of 0.0153, while its weighted realized suitability is also lower. This indicates a service--cost tradeoff rather than simultaneous improvement in both metrics. As evidence support weakens, mean $\bar{\xi}_i(t)$ decreases from 0.12910 to 0.005117 and $1.52\times10^{-7}$ for the high, medium, and low evidence support, respectively. CTP-MAPPO's  aggregate cost remains near 0.30, while suitability differences between configurations narrow. The reduced effective support attenuates the training-time confidence-qualified auxiliary prior, while the comparisons characterize complete guidance configurations under each support regime.

Fig.~\ref{fig:Ablation}(c) isolates counterfactual (CF) credit by setting $\beta_{\mathrm{cf}}=0$ in the ablation while retaining the other training settings. After 200 training episodes, the held-out aggregate cost decreases from 0.8181 without CF to 0.2966 with CF, a 63.7\% reduction. The horizon-normalized area under the held-out cost curve is also lower by 0.4773 (95\% CI: [0.3300, 0.6246]). These results demonstrate improved cost-oriented learning of joint gate--server--ratio decisions within the evaluated training budget under shared MEC contention.

\subsection{External Trust-Aware Comparison Across Semantic Contrast}

\begin{figure*}[t]
\centering
\includegraphics[width=0.85\textwidth]{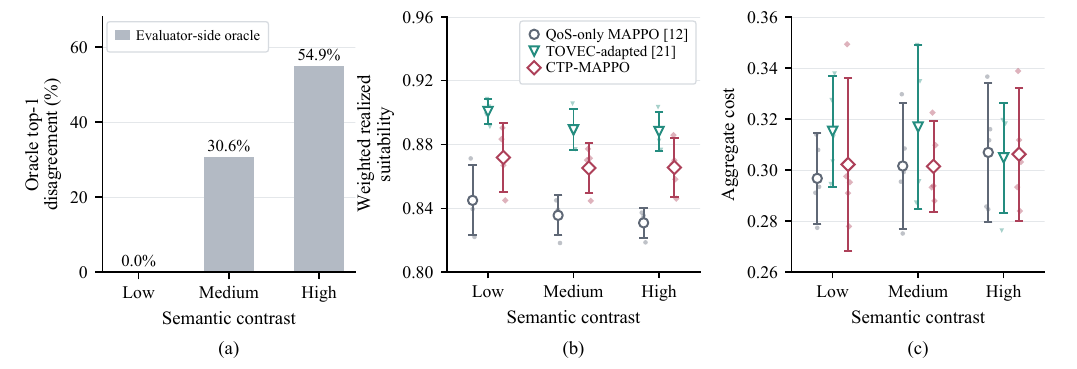}
\caption{\footnotesize
External trust-aware comparison across semantic contrast. (a) Evaluator-only oracle top-1 disagreement between task-conditioned and task-agnostic service references, evaluated over 4,800 calibration task instances per condition. (b) Weighted realized suitability and (c) aggregate cost across three matched offloading schemes. Mean markers and vertical error bars denote cross-seed means and 95\% confidence intervals, respectively. Panels (b)--(c) use five independent training seeds.
}
\label{fig:External}
\end{figure*}

Fig.~\ref{fig:External}(a) reports evaluator-only top-1 disagreement between task-conditioned and task-agnostic service references. Disagreement increases from 0\% at low semantic contrast to 30.56\% and 54.94\% at medium and high contrast, respectively. These values characterize differences in the reference server preferences, while Fig.~\ref{fig:External}(b) and Fig.~\ref{fig:External}(c) evaluate the corresponding trained offloading
policies. In Fig.~\ref{fig:External}(b), TOVEC-adapted attains higher mean weighted realized suitability than CTP-MAPPO across the evaluated contrast conditions. Fig.~\ref{fig:External}(c) shows lower aggregate-cost point estimates for CTP-MAPPO at low and medium semantic contrast, but not at high contrast. These results indicate different service--cost operating points rather than a consistent cost advantage across all contrast levels.

\subsection{Runtime Overhead}

Table~\ref{tab:runtime_overhead} reports all-terminal CPU computation times for actor inference, cloud-side TCSF generation, and training-only counterfactual rollout. From $(N,M)=(4,5)$ to $(16,10)$, actor time rises from 1.18 to 1.47~ms and TCSF generation from 3.18 to 28.19~ms. The sum of the separately measured actor and TCSF computation times increases from 4.36 to 29.66~ms, with TCSF accounting for 98.9\% of the increase. Training-only counterfactual forward time rises from 8.26 to 59.00~ms.

\begin{table}[!t]
\caption{Architecture-Level Computation Time Under Two MEC Topologies}
\label{tab:runtime_overhead}
\centering
\footnotesize
\setlength{\tabcolsep}{4pt}
\renewcommand{\arraystretch}{1.15}
\begin{tabular}{@{}ccrrrr@{}}
\hline
$N$ & $M$ &
\shortstack{Actor\\(ms)} &
\shortstack{TCSF\\(ms)} &
\shortstack{Online\\(ms)} &
\shortstack{CF rollout\\(ms)} \\
\hline
4  & 5  & 1.18 & 3.18  & 4.36  & 8.26 \\
16 & 10 & 1.47 & 28.19 & 29.66 & 59.00 \\
\hline
\end{tabular}
\par\vspace{3pt}
\noindent\parbox{\columnwidth}{%
    \raggedright\scriptsize
    Actor, TCSF, and CF times are all-terminal CPU medians. Online sums separately measured Actor and TCSF medians (not end-to-end latency). CF is training-only forward work, excluding backward/optimizer updates.
    \par
}
\end{table}

\section{Conclusions}
\label{sec:conclusion}
In this paper, we have investigated trustworthy multi-terminal MEC offloading under partial observability and shared MEC contention. We have introduced TCSF, which transforms the current task profile and frozen eligible service evidence into server-specific suitability scores and support confidence values, providing pre-decision cloud-to-terminal guidance without exposing raw service records. Furthermore, we have formulated trustworthy partial offloading as a Dec-POMDP and developed CTP-MAPPO. Specifically, CTP-MAPPO combines a recurrent autoregressive gate–server–ratio actor with a confidence-qualified TCSF prior restricted to server selection and a training-only action critic for reliability-gated counterfactual credit. Multi-seed experiments have shown that task-conditioned service evidence provides more informative candidate-server rankings than equal-weight global scoring, while support confidence explicitly characterizes evidence sufficiency and freshness. Counterfactual credit improves aggregate-cost learning within the evaluated training budget. External trust-aware comparisons have further revealed distinct service-suitability and cost operating points, demonstrating the importance of evaluating service quality and overall offloading performance separately.

\balance

\bibliography{ref}% 指向同一个目录下的PU.bib 文件

@ARTICLE{DONGJEIT2024,
  author={Dong, Y. and Zhang, J. and Xie, C. and Li, Z.},
  journal={J. Electron. Inf. Technol.},
  title={A survey of key issues in edge intelligent computing under cloud-edge-terminal architecture: Computing optimization and computing offloading},
  year={Mar. 2024},
  volume={46},
  number={3},
  pages={765--785},
  doi={10.11999/JEIT230390}
}

@ARTICLE{Gu2024CET,
  author={Gu, H. and Zhao, L. and Han, Z. and Zheng, G. and Song, S.},
  journal={IEEE Commun. Surveys Tuts.},
  title={{AI}-enhanced cloud-edge-terminal collaborative network: Survey, applications, and future directions},
  year={2nd Quart. 2024},
  volume={26},
  number={2},
  pages={1322--1385},
  doi={10.1109/COMST.2023.3349892}
}

@ARTICLE{Yan2026Collaborative,
  author={Yan, X. and Chen, N. and Ni, Z. and Xue, H. and Sun, H. and Chen, H.},
  journal={IEEE Internet Things J.},
  title={Collaborative offloading for interacting users in cloud-edge-terminal networks},
  year={Jan. 2026},
  volume={13},
  number={1},
  pages={637--649},
  doi={10.1109/JIOT.2025.3625670}
}

@ARTICLE{ji2024semantic_twc,
  author={Ji, Z. and Qin, Z. and Tao, X. and Han, Z.},
  journal={IEEE Trans. Wireless Commun.},
  title={Resource optimization for semantic-aware networks with task offloading},
  year={Sep. 2024},
  volume={23},
  number={9},
  pages={12284--12296},
  doi={10.1109/TWC.2024.3390407}
}

@ARTICLE{li2025mappo_mec,
  author={Li, H. and Xiong, K. and Lu, Y. and Chen, W. and Fan, P. and Letaief, K. B.},
  journal={IEEE Trans. Mobile Comput.},
  title={Collaborative task offloading and resource allocation in small-cell {MEC}: A multi-agent {PPO}-based scheme},
  year={Mar. 2025},
  volume={24},
  number={3},
  pages={2346--2359},
  doi={10.1109/TMC.2024.3496536}
}

@ARTICLE{xu2025trustworthy_twc,
  author={Xu, C. and Zhang, P. and Yu, H. and Li, Y.},
  journal={IEEE Trans. Wireless Commun.},
  title={Dynamic blockchain-empowered trustworthy end-edge collaborative computing via rotating multi-agent {DRL}},
  volume={24},
  number={6},
  pages={4864--4878},
  year={Jun. 2025},
  doi={10.1109/TWC.2025.3544478}
}

@ARTICLE{xu2025secure_iotj,
  author={Xu, C. and Zhang, P. and Xia, X. and Kong, L. and Zeng, P. and Yu, H.},
  journal={IEEE Internet Things J.},
  title={Digital-twin-assisted intelligent secure task offloading and caching in blockchain-based vehicular edge computing networks},
  year={Feb. 2025},
  volume={12},
  number={4},
  pages={4128--4143},
  doi={10.1109/JIOT.2024.3482870}
}

@ARTICLE{chen2024semantic_multitask,
  author={Chen, Xuyang and Feng, Daquan and Jiang, Wei and Luo, Qu and Chen, Gaojie and Sun, Yao},
  journal = {IEEE Trans. Netw. Sci. Eng.},
  title={{QoE}-driven multi-task offloading for semantic-aware edge computing systems},
  year={Feb. 2026},
  volume={13},
  number={},
  pages={7100-7117},
  doi={10.1109/TNSE.2026.3662899}}

@ARTICLE{tang2022drlTaskOffloadingTMC,
  author={Tang, M. and Wong, V. W. S.},
  journal={IEEE Trans. Mobile Comput.},
  title={Deep reinforcement learning for task offloading in mobile edge computing systems},
  year={Jun. 2022},
  volume={21},
  number={6},
  pages={1985--1997},
  doi={10.1109/TMC.2020.3036871}
}

@ARTICLE{gao2024largeScaleMARLMEC,
  author={Gao, Z. and Yang, L. and Dai, Y.},
  journal={IEEE Internet Things J.},
  title={Large-scale cooperative task offloading and resource allocation in heterogeneous {MEC} systems via multiagent reinforcement learning},
  year={Jan. 2024},
  volume={11},
  number={2},
  pages={2303--2321},
  doi={10.1109/JIOT.2023.3292387}
}

@ARTICLE{Zhu2026Trust,
  author={Zhu, Botao and Wang, Jeslyn and Niyato, Dusit and Wang, Xianbin},
  journal={IEEE Netw.},
  title={Trust Semantics Distillation for Collaborator Selection via Memory-Augmented Agentic {AI}},
  year={May 2026},
  volume={40},
  number={3},
  pages={168-175},
  doi={10.1109/MNET.2026.3660505}}

@ARTICLE{hou2024hierarchicalTaskOffloadingTWC,
  author={Hou, Y. and Wei, Z. and Zhang, R. and Cheng, X. and Yang, L.},
  journal={IEEE Trans. Wireless Commun.},
  title={Hierarchical task offloading for vehicular fog computing based on multi-agent deep reinforcement learning},
  year={Apr. 2024},
  volume={23},
  number={4},
  pages={3074--3085},
  doi={10.1109/TWC.2023.3305321}
}

@ARTICLE{huang2026tovec,
  author={Huang, M. and Cao, R. and Deng, T. and Tang, X. and Liu, W.},
  journal={Future Gener. Comput. Syst.},
  title={A trustworthy task offloading system for heterogeneous vehicle-edge-cloud collaboration scenarios},
  volume={176},
  note    = {{Art. no.} 108128},
  year  = {2026},
  month = mar,
  doi={10.1016/j.future.2025.108128}

}

@ARTICLE{zhu2026tcto,
  author  = {Zhu, X. and Hao, F. and Lei, M. and Nasridinov, A. and Shang, J. and Yu, Z. and Guo, L.},
  journal = {Future Gener. Comput. Syst.},
  title   = {Trust-aware caching-constrained tasks offloading in multi-access edge computing},
  year    = {2026},
  month   = feb,
  volume  = {175},
  note    = {{Art. no.} 108033},
  doi     = {10.1016/j.future.2025.108033}
}

@article{Wang2024HybridPPO,
  author  = {Ting Wang and Yuxiang Deng and Zhao Yang and
             Yang Wang and Haibin Cai},
  title   = {Parameterized Deep Reinforcement Learning With Hybrid
             Action Space for Edge Task Offloading},
  journal = {IEEE Internet Things J.},
  year    = {Mar. 2024},
  volume  = {11},
  number  = {6},
  pages   = {10754--10767},
  doi     = {10.1109/JIOT.2023.3327121}
}

@INPROCEEDINGS{lee2024adaptive_ope,
  author={Lee, Jeonghwan and Ma, Cong},
  booktitle={Proc. Adv. Neural Inf. Process. Syst. (NeurIPS)},
  title={Off-Policy Estimation With Adaptively Collected Data:
         The Power of Online Learning},
  pages={133908--133947},
  year={Vancouver, Canada, Dec. 2024}
}

@INPROCEEDINGS{yu2022mappo,
  author={Yu, Chao and Velu, Akash and Vinitsky, Eugene and
          Gao, Jiaxuan and Wang, Yu and Bayen, Alexandre and Wu, Yi},
  booktitle={Proc. Adv. Neural Inf. Process. Syst. (NeurIPS)},
  title={The Surprising Effectiveness of {PPO} in Cooperative
         Multi-Agent Games},
  pages={24611--24624},
  year={New Orleans, Louisiana, USA, Nov. 2022},
  doi={10.52202/068431-1787}
}

@INPROCEEDINGS{ni2022recurrent_pomdp,
  author={Ni, Tianwei and Eysenbach, Benjamin and
          Salakhutdinov, Ruslan},
  booktitle={Proc. Int. Conf. Mach. Learn. (ICML)},
  title={Recurrent Model-Free {RL} Can Be a Strong Baseline for
         Many {POMDP}s},
  pages = {16691--16723},
  year={Baltimore, MD, USA, Jul. 2022}
}

@INPROCEEDINGS{schulman2016gae,
  author={Schulman, John and Moritz, Philipp and Levine, Sergey
          and Jordan, Michael I. and Abbeel, Pieter},
  booktitle = {Proc. Int. Conf. Learn. Represent. (ICLR)},
  title={High-Dimensional Continuous Control Using Generalized
         Advantage Estimation},
  year={San Juan, Puerto Rico, May 2016}
}

@ARTICLE{Aggarwal2026Distributed,
  author={Aggarwal, Shubham and Zaman, Muhammad Aneeq uz and Bastopcu, Melih and Ulukus, Sennur and Başar, Tamer},
  journal={IEEE Trans. Mobile Comput.},
  title={Distributed Offloading in Multi-Access Edge Computing Systems: {A} Mean-Field Perspective},
  year={Jun. 2026},
  volume={25},
  number={6},
  pages={7592-7610},
  doi={10.1109/TMC.2025.3642928}}

@article{wang2025hybridmec,
  author  = {Ji Wang and Miao Zhang and Quanjun Yin and
             Lujia Yin and Yong Peng},
  title   = {Multi-Agent Reinforcement Learning for Task Offloading
             with Hybrid Decision Space in Multi-Access Edge Computing},
  journal = {Ad Hoc Netw.},
  volume  = {166},
  pages   = {103671},
  year    = {Jan. 2025},
  doi     = {10.1016/j.adhoc.2024.103671}
}

@article{nasir2026relto,
  author  = {Anam Nasir and Xiang He and Teng Wang and
             Haomai Shi and Zhongjie Wang},
  title   = {{RELTO}: A Reliability-Oriented {DRL} Approach with
             Context-Aware Adaptive Reward Weighting for
             Multi-Objective Task Offloading in {MEC}},
  journal = {Ad Hoc Netw.},
  volume  = {181},
  pages   = {104065},
  year    = {Feb. 2026},
  doi     = {10.1016/j.adhoc.2025.104065}
}

@article{dong2025delaysensitive,
  author  = {C. Dong and W. Li and Z. Zhou and X. Chen and Z. Tian and W. Wen},
  title   = {Delay-Sensitive Task Offloading With Edge Caching Through
             Martingale-Based Deep Reinforcement Learning},
  journal = {IEEE Trans. Mobile Comput.},
  volume  = {24},
  number  = {7},
  pages   = {6225--6242},
  year    = {Jul. 2025},
  doi     = {10.1109/TMC.2025.3540413}
}

@article{wu2025aigcoffloading,
  author  = {J. Wu and Xinyi Zhuang and M. Tang and L. Gao},
  title   = {{QoE}-Aware Offloading and Resource Allocation for
             {MEC}-Empowered {AIGC} Services},
  journal = {IEEE Trans. Mobile Comput.},
  volume  = {24},
  number  = {10},
  pages   = {9664--9682},
  year    = {Oct. 2025},
  doi     = {10.1109/TMC.2025.3563027}
}

@article{bounaira2025trustworthy,
  author  = {Soumaya Bounaira and Ahmed Alioua and
             Anna Maria Vegni and Ibraheem Shayea},
  title   = {Trustworthy Computation Offloading in Digital Twin
             Edge Networks: {A} Hierarchical Game-Based Approach},
  journal = {Ad Hoc Netw.},
  volume  = {179},
  pages   = {104008},
  year    = {Dec. 2025},
  doi     = {10.1016/j.adhoc.2025.104008}
}

@article{huang2026crossarea,
  author  = {Mingfeng Huang and Anfeng Liu and
             Houbing Herbert Song and Tian Wang},
  title   = {A Trusted Task Offloading Scheme Based on Cross-Area
             {MEC}-{MEC} Collaboration for Vehicular Network Load Balancing},
  journal = {Future Gener. Comput. Syst.},
  volume  = {182},
  pages   = {108457},
  year    = {Sep. 2026},
  doi     = {10.1016/j.future.2026.108457}
}

@article{cheng2025mfte,
  author  = {Minglong Cheng and Wei Chen and Weidong Fang and
             Zehua Wang and Tingting Xu and Jueting Liu and
             Victor C. M. Leung},
  title   = {{MFTE}: Multifactor and Fuzzy Trust Evaluation for
             Federated Learning in Mobile Edge Computing},
  journal = {Comput. Netw.},
  volume  = {265},
  pages   = {111340},
  year    = {Jun. 2025},
  doi     = {10.1016/j.comnet.2025.111340}
}

@article{yang2025dynamictrust,
  author  = {Hao Yang and Liangmin Guo and Taochun Wang and Chengmei Lv},
  title   = {A Novel Lightweight Dynamic Trust Evaluation Model for
             Edge Computing},
  journal = {IEEE Trans. Netw. Serv. Manag.},
  volume  = {22},
  number  = {4},
  pages   = {3542--3554},
  year    = {May 2025},
  doi     = {10.1109/TNSM.2025.3570290}
}

@ARTICLE{Huang2024JSAC,
  author={Huang, Chong and Chen, Gaojie and Xiao, Pei and Xiao, Yue and Han, Zhu and Chambers, Jonathon A.},
  journal={IEEE J. Sel. Areas Commun.},
  title={Joint Offloading and Resource Allocation for Hybrid Cloud and Edge Computing in {SAGINs}: {A} Decision Assisted Hybrid Action Space Deep Reinforcement Learning Approach},
  year={May 2024},
  volume={42},
  number={5},
  pages={1029-1043},
  doi={10.1109/JSAC.2024.3365899}}

@ARTICLE{Liu2025TSC,
  author={Liu, Jianhua and Wang, Xin and Yu, Shui and Xue, Guangtao and Li, Minglu},
  journal={IEEE Trans. Serv. Comput.},
  title={Trustworthy Multi-Hop Cooperative Task Offloading in Device-Edge-Cloud Computing},
  year={Nov.-Dec. 2025},
  volume={18},
  number={6},
  pages={4304-4317},
  doi={10.1109/TSC.2025.3615156}}

@ARTICLE{Chen2026Continuity,
  author={Chen, Xiangchun and Cao, Jiannong and Cao, Rui and Sahni, Yuvraj and Zhang, Mingjin and Ji, Yusheng},
  journal={IEEE Trans. Mobile Comput.},
  title={Decentralized Task Offloading in Collaborative Edge Computing: {A} Digital Twin Assisted Multi-Agent Reinforcement Learning Approach},
  year={Apr. 2026},
  volume={25},
  number={4},
  pages={4776-4790},
  doi={10.1109/TMC.2025.3628502}}

@ARTICLE{Wang2025Honesty,
  author={Wang, Jianhui and Li, Zhetao and Liu, Haolin and Qiu, Tie and Luo, Hongbin},
  journal={IEEE Trans. Mobile Comput.},
  title={A Trust-Based Computation Offloading Framework in Mobile Cloud-Edge Computing Networks},
  year={2025},
  volume={24},
  number={6},
  pages={5370-5385},
  doi={10.1109/TMC.2025.3530480}}

@ARTICLE{Zhu2026TNSE,
  author={Zhu, Botao and Wang, Xianbin},
  journal={IEEE Trans. Netw. Sci. Eng.},
  title={Networked Physical Computing: {A} New Paradigm for Effective Task Completion via Hypergraph Aided Trusted Task-Resource Matching},
  year={Feb. 2026},
  volume={13},
  number={},
  pages = {1226--1242},
  doi={10.1109/TNSE.2025.3592859}}

@article{Chen2026CorrelationSurface,
  author  = {B. Chen and D. Huang and H. Zhu
             and L. Zhu and W. Zhou and S. Wang
             and Y. Fang and W. Lin},
  title   = {From Global to Granular: Revealing {IQA}
             Model Performance via Correlation Surface},
  journal = {IEEE Trans. Pattern Anal. Mach. Intell.	},
  volume  = {48},
  number  = {10},
  pages   = {13099--13116},
  year    = {Oct. 2026},
  doi     = {10.1109/TPAMI.2026.3705184}
}

@article{Banerjee2025TrainingVariability,
  author  = {S. Banerjee and T. Marrinan and
             R. Cannon and T. Chiang and A. D. Sarwate},
  title   = {Measuring Training Variability From
             Stochastic Optimization Using Robust
             Nonparametric Testing},
  journal = {IEEE J. Sel. Top. Signal Process.	},
  volume  = {19},
  number  = {7},
  pages   = {1477--1492},
  year    = {Oct. 2025},
  doi     = {10.1109/JSTSP.2025.3583140}
}
\bibliographystyle{ieeetr}
\end{document}